%% file: main.tex
\documentclass[10pt,twocolumn]{article}
\usepackage[letterpaper,margin=0.75in,columnsep=0.28in]{geometry}
\usepackage[T1]{fontenc}
\usepackage[utf8]{inputenc}
\usepackage{amsmath}
\usepackage{newtxtext,newtxmath}
\usepackage[scaled=0.94]{zi4}
\usepackage{microtype}
\usepackage{graphicx}
\usepackage{array}
\usepackage{booktabs}
\usepackage{xcolor}
\usepackage{listings}
\usepackage{tikz}
\usetikzlibrary{arrows.meta}
\usepackage{enumitem}
\usepackage[font=small,labelfont=bf]{caption}
\usepackage[numbers,sort&compress]{natbib}
\PassOptionsToPackage{hyphens}{url}
\usepackage[hidelinks]{hyperref}
\usepackage[capitalise,noabbrev]{cleveref}

\setlist{nosep,leftmargin=1.2em}
\newcommand{\x}{\ensuremath{\times}}
\newcommand{\op}[1]{\texttt{#1}}
\DeclareUrlCommand\pass{\urlstyle{tt}}
\newcolumntype{L}[1]{>{\raggedright\arraybackslash}p{#1}}

\newcommand{\Rq}{\ensuremath{R_q}}
\newcommand{\Zq}{\ensuremath{\mathbb{Z}_q}}
\newcommand{\sys}{\textsc{pqc-mlir}}

\makeatletter
\newcommand{\N}[1]{\@ifundefined{N@#1}{\errmessage{gen/numbers.tex has no #1}}{\csname N@#1\endcsname}}
\makeatother
\input{gen/numbers}

\definecolor{newdialect}{HTML}{DCE8F8}
\definecolor{accent}{HTML}{2A78D6}
\definecolor{muted}{HTML}{52514E}
\lstdefinestyle{mlir}{
  basicstyle=\ttfamily\fontsize{7.3}{8.9}\selectfont,
  columns=fullflexible,
  keepspaces=true,
  showstringspaces=false,
  commentstyle=\color{muted},
  morecomment=[l]{//},
  aboveskip=3pt,
  belowskip=1pt,
  xleftmargin=0pt,
}
\title{\bfseries pqc-mlir: Performance-Portable Compilation of Post-Quantum Cryptography Across CPU Architectures}
\author{
    Hsuan-Yun Hung$^{1}$, Jenq-Kuen Lee$^{1}$, and Jia-Hui Su$^{2}$\\[4pt]
    {\normalsize
    $^{1}$Department of Computer Science, National Tsing Hua University, Taiwan}\\
    {\normalsize
    $^{2}$Electronic and Optoelectronic System Research Laboratories,
Industrial Technology Research Institute, Hsinchu, Taiwan}\\[2pt]
    {\small
    \texttt{\{hyhung, jklee\}@pllab.cs.nthu.edu.tw},
    \texttt{alansu1119@itri.org.tw}}
}
\date{}

\begin{document}
\maketitle

\begin{abstract}
Fast implementations of standardized post-quantum cryptography rely heavily on architecture-specific optimizations, making performance portability difficult to achieve. We present pqc-mlir, an MLIR-based compiler that generates high-performance implementations of ML-KEM and ML-DSA for RISC-V, x86-64, and AArch64 from a unified algorithmic description.
Four domain-specific dialects preserve cryptographic semantics across algorithm expansion, module-lattice sampling, polynomial arithmetic, and SHA-3 computation. These abstractions enable both kernel-level and cross-kernel optimizations, including bound-aware modular arithmetic, vectorized rejection sampling, cost-driven Keccak batching, row-wise hashing, and sparse polynomial multiplication. A shared vector lowering framework targets RVV, AVX2, AVX-512, and NEON, complemented by target-specific configurations and generated Keccak assembly.
Across 90 benchmark cases on five platform configurations, pqc-mlir achieves lower median execution times than liboqs 0.16.0 in all measured cases, with relative execution times ranging from 0.25× to 0.97×. Compared with standalone builds of the native implementations bundled in liboqs 0.16.0, the generated code achieves lower median execution times in 86 of 90 cases. The proposed optimizations provide geometric-mean speedups of 2.0–4.9× over scalar lowering with LLVM auto-vectorization enabled. Differential testing confirms output agreement with liboqs for all six parameter sets on the tested inputs.
These results demonstrate the potential of domain-specific compilation to achieve performance portability for post-quantum cryptography. The current system is a performance-oriented research prototype; side-channel security and formal implementation assurance remain outside the scope of this work.
\end{abstract}

\input{sections/introduction}
\input{sections/background}
\input{sections/dialects}
\input{sections/lowering}
\input{sections/optimizations}
\input{sections/evaluation}
\input{sections/correctness}
\input{sections/related}
\input{sections/conclusion}

\section*{Acknowledgments}

The authors used Claude (Anthropic) to assist with
language editing, abstract refinement, and manuscript
organization. The authors reviewed the resulting
content and take full responsibility for the accuracy
and integrity of this work.

{\footnotesize\setlength{\bibsep}{1.5pt}
\bibliographystyle{abbrvnat}
\bibliography{refs}
}

\end{document}

%% file: gen/numbers.tex
\expandafter\def\csname N@compress-all\endcsname{14--19}
\expandafter\def\csname N@count-all\endcsname{90}
\expandafter\def\csname N@count-every-round\endcsname{89}
\expandafter\def\csname N@count-faster\endcsname{90}
\expandafter\def\csname N@count-mixed-rounds\endcsname{1}
\expandafter\def\csname N@count-platforms\endcsname{5}
\expandafter\def\csname N@cum-a76-asm-dsa\endcsname{2.08}
\expandafter\def\csname N@cum-a76-asm-kem\endcsname{2.27}
\expandafter\def\csname N@cum-a76-batch-dsa\endcsname{2.43}
\expandafter\def\csname N@cum-a76-batch-kem\endcsname{2.72}
\expandafter\def\csname N@cum-a76-compress-dsa\endcsname{1.69}
\expandafter\def\csname N@cum-a76-compress-kem\endcsname{1.94}
\expandafter\def\csname N@cum-a76-forms-dsa\endcsname{1.42}
\expandafter\def\csname N@cum-a76-forms-kem\endcsname{1.70}
\expandafter\def\csname N@cum-a76-fusion-dsa\endcsname{1.76}
\expandafter\def\csname N@cum-a76-fusion-kem\endcsname{1.94}
\expandafter\def\csname N@cum-a76-narrow-dsa\endcsname{1.35}
\expandafter\def\csname N@cum-a76-narrow-kem\endcsname{1.65}
\expandafter\def\csname N@cum-a76-packing-dsa\endcsname{2.43}
\expandafter\def\csname N@cum-a76-packing-kem\endcsname{2.82}
\expandafter\def\csname N@cum-a76-sparse-dsa\endcsname{1.76}
\expandafter\def\csname N@cum-a76-sparse-kem\endcsname{1.94}
\expandafter\def\csname N@cum-a76-strips-dsa\endcsname{1.36}
\expandafter\def\csname N@cum-a76-strips-kem\endcsname{1.51}
\expandafter\def\csname N@cum-riscv-asm-dsa\endcsname{2.05}
\expandafter\def\csname N@cum-riscv-asm-kem\endcsname{2.08}
\expandafter\def\csname N@cum-riscv-compress-dsa\endcsname{1.55}
\expandafter\def\csname N@cum-riscv-compress-kem\endcsname{1.59}
\expandafter\def\csname N@cum-riscv-forms-dsa\endcsname{1.31}
\expandafter\def\csname N@cum-riscv-forms-kem\endcsname{1.39}
\expandafter\def\csname N@cum-riscv-fusion-dsa\endcsname{1.57}
\expandafter\def\csname N@cum-riscv-fusion-kem\endcsname{1.60}
\expandafter\def\csname N@cum-riscv-narrow-dsa\endcsname{1.30}
\expandafter\def\csname N@cum-riscv-narrow-kem\endcsname{1.39}
\expandafter\def\csname N@cum-riscv-packing-dsa\endcsname{2.04}
\expandafter\def\csname N@cum-riscv-packing-kem\endcsname{2.12}
\expandafter\def\csname N@cum-riscv-sparse-dsa\endcsname{1.57}
\expandafter\def\csname N@cum-riscv-sparse-kem\endcsname{1.59}
\expandafter\def\csname N@cum-riscv-strips-dsa\endcsname{1.30}
\expandafter\def\csname N@cum-riscv-strips-kem\endcsname{1.32}
\expandafter\def\csname N@cum-x86-batch-dsa\endcsname{3.84}
\expandafter\def\csname N@cum-x86-batch-kem\endcsname{4.22}
\expandafter\def\csname N@cum-x86-compress-dsa\endcsname{1.44}
\expandafter\def\csname N@cum-x86-compress-kem\endcsname{1.77}
\expandafter\def\csname N@cum-x86-forms-dsa\endcsname{1.21}
\expandafter\def\csname N@cum-x86-forms-kem\endcsname{1.51}
\expandafter\def\csname N@cum-x86-fusion-dsa\endcsname{1.49}
\expandafter\def\csname N@cum-x86-fusion-kem\endcsname{1.77}
\expandafter\def\csname N@cum-x86-narrow-dsa\endcsname{1.21}
\expandafter\def\csname N@cum-x86-narrow-kem\endcsname{1.47}
\expandafter\def\csname N@cum-x86-packing-dsa\endcsname{4.06}
\expandafter\def\csname N@cum-x86-packing-kem\endcsname{4.91}
\expandafter\def\csname N@cum-x86-rows-dsa\endcsname{4.07}
\expandafter\def\csname N@cum-x86-rows-kem\endcsname{4.44}
\expandafter\def\csname N@cum-x86-sparse-dsa\endcsname{1.48}
\expandafter\def\csname N@cum-x86-sparse-kem\endcsname{1.77}
\expandafter\def\csname N@cum-x86-strips-dsa\endcsname{1.21}
\expandafter\def\csname N@cum-x86-strips-kem\endcsname{1.40}
\expandafter\def\csname N@cum-x86-xor3-dsa\endcsname{3.94}
\expandafter\def\csname N@cum-x86-xor3-kem\endcsname{4.36}
\expandafter\def\csname N@gain-a76-asm-dsa\endcsname{18}
\expandafter\def\csname N@gain-a76-asm-kem\endcsname{17}
\expandafter\def\csname N@gain-a76-batch-dsa\endcsname{17}
\expandafter\def\csname N@gain-a76-batch-kem\endcsname{19}
\expandafter\def\csname N@gain-a76-compress-dsa\endcsname{19}
\expandafter\def\csname N@gain-a76-compress-kem\endcsname{14}
\expandafter\def\csname N@gain-a76-forms-dsa\endcsname{5}
\expandafter\def\csname N@gain-a76-forms-kem\endcsname{3}
\expandafter\def\csname N@gain-a76-fusion-dsa\endcsname{0}
\expandafter\def\csname N@gain-a76-fusion-kem\endcsname{-0}
\expandafter\def\csname N@gain-a76-narrow-dsa\endcsname{-0}
\expandafter\def\csname N@gain-a76-narrow-kem\endcsname{10}
\expandafter\def\csname N@gain-a76-packing-dsa\endcsname{-0}
\expandafter\def\csname N@gain-a76-packing-kem\endcsname{4}
\expandafter\def\csname N@gain-a76-sparse-dsa\endcsname{4}
\expandafter\def\csname N@gain-a76-sparse-kem\endcsname{0}
\expandafter\def\csname N@gain-a76-strips-dsa\endcsname{36}
\expandafter\def\csname N@gain-a76-strips-kem\endcsname{51}
\expandafter\def\csname N@gain-riscv-asm-dsa\endcsname{30}
\expandafter\def\csname N@gain-riscv-asm-kem\endcsname{30}
\expandafter\def\csname N@gain-riscv-compress-dsa\endcsname{19}
\expandafter\def\csname N@gain-riscv-compress-kem\endcsname{14}
\expandafter\def\csname N@gain-riscv-forms-dsa\endcsname{1}
\expandafter\def\csname N@gain-riscv-forms-kem\endcsname{0}
\expandafter\def\csname N@gain-riscv-fusion-dsa\endcsname{-0}
\expandafter\def\csname N@gain-riscv-fusion-kem\endcsname{0}
\expandafter\def\csname N@gain-riscv-narrow-dsa\endcsname{0}
\expandafter\def\csname N@gain-riscv-narrow-kem\endcsname{5}
\expandafter\def\csname N@gain-riscv-packing-dsa\endcsname{-0}
\expandafter\def\csname N@gain-riscv-packing-kem\endcsname{2}
\expandafter\def\csname N@gain-riscv-sparse-dsa\endcsname{1}
\expandafter\def\csname N@gain-riscv-sparse-kem\endcsname{0}
\expandafter\def\csname N@gain-riscv-strips-dsa\endcsname{30}
\expandafter\def\csname N@gain-riscv-strips-kem\endcsname{32}
\expandafter\def\csname N@gain-x86-batch-dsa\endcsname{158}
\expandafter\def\csname N@gain-x86-batch-kem\endcsname{139}
\expandafter\def\csname N@gain-x86-compress-dsa\endcsname{19}
\expandafter\def\csname N@gain-x86-compress-kem\endcsname{17}
\expandafter\def\csname N@gain-x86-forms-dsa\endcsname{0}
\expandafter\def\csname N@gain-x86-forms-kem\endcsname{3}
\expandafter\def\csname N@gain-x86-fusion-dsa\endcsname{0}
\expandafter\def\csname N@gain-x86-fusion-kem\endcsname{-0}
\expandafter\def\csname N@gain-x86-narrow-dsa\endcsname{0}
\expandafter\def\csname N@gain-x86-narrow-kem\endcsname{4}
\expandafter\def\csname N@gain-x86-packing-dsa\endcsname{-0}
\expandafter\def\csname N@gain-x86-packing-kem\endcsname{11}
\expandafter\def\csname N@gain-x86-rows-dsa\endcsname{3}
\expandafter\def\csname N@gain-x86-rows-kem\endcsname{2}
\expandafter\def\csname N@gain-x86-sparse-dsa\endcsname{3}
\expandafter\def\csname N@gain-x86-sparse-kem\endcsname{0}
\expandafter\def\csname N@gain-x86-strips-dsa\endcsname{21}
\expandafter\def\csname N@gain-x86-strips-kem\endcsname{40}
\expandafter\def\csname N@gain-x86-xor3-dsa\endcsname{3}
\expandafter\def\csname N@gain-x86-xor3-kem\endcsname{3}
\expandafter\def\csname N@geo-a55-dsa\endcsname{1.38}
\expandafter\def\csname N@geo-a55-kem\endcsname{1.47}
\expandafter\def\csname N@geo-a76-dsa\endcsname{1.50}
\expandafter\def\csname N@geo-a76-kem\endcsname{1.48}
\expandafter\def\csname N@geo-avx2-dsa\endcsname{1.19}
\expandafter\def\csname N@geo-avx2-kem\endcsname{1.51}
\expandafter\def\csname N@geo-avx512-dsa\endcsname{1.40}
\expandafter\def\csname N@geo-avx512-kem\endcsname{1.42}
\expandafter\def\csname N@geo-x60-dsa\endcsname{2.72}
\expandafter\def\csname N@geo-x60-kem\endcsname{2.06}
\expandafter\def\csname N@iqr-max-a55\endcsname{0.1}
\expandafter\def\csname N@iqr-max-a76\endcsname{0.1}
\expandafter\def\csname N@iqr-max-avx2\endcsname{2.0}
\expandafter\def\csname N@iqr-max-avx512\endcsname{5.4}
\expandafter\def\csname N@iqr-max-boards\endcsname{0.2}
\expandafter\def\csname N@iqr-max-x60\endcsname{0.2}
\expandafter\def\csname N@iqr-max-xeon\endcsname{5.4}
\expandafter\def\csname N@iqr-med-a55\endcsname{0.02}
\expandafter\def\csname N@iqr-med-a76\endcsname{0.01}
\expandafter\def\csname N@iqr-med-avx2\endcsname{0.29}
\expandafter\def\csname N@iqr-med-avx512\endcsname{0.20}
\expandafter\def\csname N@iqr-med-boards\endcsname{0.01--0.09}
\expandafter\def\csname N@iqr-med-x60\endcsname{0.09}
\expandafter\def\csname N@iqr-med-xeon\endcsname{0.20--0.29}
\expandafter\def\csname N@less-a76-asm-all\endcsname{12--18}
\expandafter\def\csname N@less-a76-asm-decaps\endcsname{13--15}
\expandafter\def\csname N@less-a76-asm-encaps\endcsname{14--15}
\expandafter\def\csname N@less-a76-asm-keygen\endcsname{15--18}
\expandafter\def\csname N@less-a76-asm-sign\endcsname{12--13}
\expandafter\def\csname N@less-a76-asm-verify\endcsname{15--17}
\expandafter\def\csname N@less-a76-batch-all\endcsname{7--20}
\expandafter\def\csname N@less-a76-batch-decaps\endcsname{15--19}
\expandafter\def\csname N@less-a76-batch-encaps\endcsname{11--19}
\expandafter\def\csname N@less-a76-batch-keygen\endcsname{14--19}
\expandafter\def\csname N@less-a76-batch-sign\endcsname{7--11}
\expandafter\def\csname N@less-a76-batch-verify\endcsname{14--20}
\expandafter\def\csname N@less-a76-compress-all\endcsname{6--22}
\expandafter\def\csname N@less-a76-compress-decaps\endcsname{8--13}
\expandafter\def\csname N@less-a76-compress-encaps\endcsname{10--15}
\expandafter\def\csname N@less-a76-compress-keygen\endcsname{10--22}
\expandafter\def\csname N@less-a76-compress-sign\endcsname{6--10}
\expandafter\def\csname N@less-a76-compress-verify\endcsname{16--19}
\expandafter\def\csname N@less-a76-forms-all\endcsname{2--8}
\expandafter\def\csname N@less-a76-forms-decaps\endcsname{3--5}
\expandafter\def\csname N@less-a76-forms-encaps\endcsname{2--4}
\expandafter\def\csname N@less-a76-forms-keygen\endcsname{2--3}
\expandafter\def\csname N@less-a76-forms-sign\endcsname{8}
\expandafter\def\csname N@less-a76-forms-verify\endcsname{4}
\expandafter\def\csname N@less-a76-fusion-all\endcsname{0}
\expandafter\def\csname N@less-a76-fusion-decaps\endcsname{0}
\expandafter\def\csname N@less-a76-fusion-encaps\endcsname{0}
\expandafter\def\csname N@less-a76-fusion-keygen\endcsname{0}
\expandafter\def\csname N@less-a76-fusion-sign\endcsname{0}
\expandafter\def\csname N@less-a76-fusion-verify\endcsname{0}
\expandafter\def\csname N@less-a76-narrow-all\endcsname{0--11}
\expandafter\def\csname N@less-a76-narrow-decaps\endcsname{9--11}
\expandafter\def\csname N@less-a76-narrow-encaps\endcsname{8--9}
\expandafter\def\csname N@less-a76-narrow-keygen\endcsname{0--8}
\expandafter\def\csname N@less-a76-narrow-sign\endcsname{0}
\expandafter\def\csname N@less-a76-narrow-verify\endcsname{0}
\expandafter\def\csname N@less-a76-packing-all\endcsname{0--6}
\expandafter\def\csname N@less-a76-packing-decaps\endcsname{4--6}
\expandafter\def\csname N@less-a76-packing-encaps\endcsname{3--5}
\expandafter\def\csname N@less-a76-packing-keygen\endcsname{0--5}
\expandafter\def\csname N@less-a76-packing-sign\endcsname{0}
\expandafter\def\csname N@less-a76-packing-verify\endcsname{0}
\expandafter\def\csname N@less-a76-sparse-all\endcsname{0--13}
\expandafter\def\csname N@less-a76-sparse-decaps\endcsname{0}
\expandafter\def\csname N@less-a76-sparse-encaps\endcsname{0}
\expandafter\def\csname N@less-a76-sparse-keygen\endcsname{0}
\expandafter\def\csname N@less-a76-sparse-sign\endcsname{9--13}
\expandafter\def\csname N@less-a76-sparse-verify\endcsname{0}
\expandafter\def\csname N@less-a76-strips-all\endcsname{13--43}
\expandafter\def\csname N@less-a76-strips-decaps\endcsname{33--38}
\expandafter\def\csname N@less-a76-strips-encaps\endcsname{32--36}
\expandafter\def\csname N@less-a76-strips-keygen\endcsname{13--32}
\expandafter\def\csname N@less-a76-strips-sign\endcsname{36--43}
\expandafter\def\csname N@less-a76-strips-verify\endcsname{14--23}
\expandafter\def\csname N@less-riscv-asm-all\endcsname{18--27}
\expandafter\def\csname N@less-riscv-asm-decaps\endcsname{21--23}
\expandafter\def\csname N@less-riscv-asm-encaps\endcsname{22--23}
\expandafter\def\csname N@less-riscv-asm-keygen\endcsname{24--27}
\expandafter\def\csname N@less-riscv-asm-sign\endcsname{18--20}
\expandafter\def\csname N@less-riscv-asm-verify\endcsname{24--26}
\expandafter\def\csname N@less-riscv-compress-all\endcsname{7--21}
\expandafter\def\csname N@less-riscv-compress-decaps\endcsname{8--13}
\expandafter\def\csname N@less-riscv-compress-encaps\endcsname{10--15}
\expandafter\def\csname N@less-riscv-compress-keygen\endcsname{11--20}
\expandafter\def\csname N@less-riscv-compress-sign\endcsname{7--11}
\expandafter\def\csname N@less-riscv-compress-verify\endcsname{18--21}
\expandafter\def\csname N@less-riscv-forms-all\endcsname{0--2}
\expandafter\def\csname N@less-riscv-forms-decaps\endcsname{0}
\expandafter\def\csname N@less-riscv-forms-encaps\endcsname{0}
\expandafter\def\csname N@less-riscv-forms-keygen\endcsname{0--1}
\expandafter\def\csname N@less-riscv-forms-sign\endcsname{0--2}
\expandafter\def\csname N@less-riscv-forms-verify\endcsname{0--1}
\expandafter\def\csname N@less-riscv-fusion-all\endcsname{-2--1}
\expandafter\def\csname N@less-riscv-fusion-decaps\endcsname{0--1}
\expandafter\def\csname N@less-riscv-fusion-encaps\endcsname{0}
\expandafter\def\csname N@less-riscv-fusion-keygen\endcsname{-1--0}
\expandafter\def\csname N@less-riscv-fusion-sign\endcsname{-2--0}
\expandafter\def\csname N@less-riscv-fusion-verify\endcsname{0--1}
\expandafter\def\csname N@less-riscv-narrow-all\endcsname{-1--5}
\expandafter\def\csname N@less-riscv-narrow-decaps\endcsname{5}
\expandafter\def\csname N@less-riscv-narrow-encaps\endcsname{4--5}
\expandafter\def\csname N@less-riscv-narrow-keygen\endcsname{0--5}
\expandafter\def\csname N@less-riscv-narrow-sign\endcsname{-1--0}
\expandafter\def\csname N@less-riscv-narrow-verify\endcsname{0--1}
\expandafter\def\csname N@less-riscv-packing-all\endcsname{-1--4}
\expandafter\def\csname N@less-riscv-packing-decaps\endcsname{3--4}
\expandafter\def\csname N@less-riscv-packing-encaps\endcsname{1--3}
\expandafter\def\csname N@less-riscv-packing-keygen\endcsname{-1--3}
\expandafter\def\csname N@less-riscv-packing-sign\endcsname{-1--1}
\expandafter\def\csname N@less-riscv-packing-verify\endcsname{-1}
\expandafter\def\csname N@less-riscv-sparse-all\endcsname{0--6}
\expandafter\def\csname N@less-riscv-sparse-decaps\endcsname{0}
\expandafter\def\csname N@less-riscv-sparse-encaps\endcsname{0}
\expandafter\def\csname N@less-riscv-sparse-keygen\endcsname{0}
\expandafter\def\csname N@less-riscv-sparse-sign\endcsname{3--6}
\expandafter\def\csname N@less-riscv-sparse-verify\endcsname{0}
\expandafter\def\csname N@less-riscv-strips-all\endcsname{11--38}
\expandafter\def\csname N@less-riscv-strips-decaps\endcsname{26--31}
\expandafter\def\csname N@less-riscv-strips-encaps\endcsname{22--28}
\expandafter\def\csname N@less-riscv-strips-keygen\endcsname{15--22}
\expandafter\def\csname N@less-riscv-strips-sign\endcsname{30--38}
\expandafter\def\csname N@less-riscv-strips-verify\endcsname{11--19}
\expandafter\def\csname N@less-x86-batch-all\endcsname{49--68}
\expandafter\def\csname N@less-x86-batch-decaps\endcsname{58--64}
\expandafter\def\csname N@less-x86-batch-encaps\endcsname{55--64}
\expandafter\def\csname N@less-x86-batch-keygen\endcsname{49--68}
\expandafter\def\csname N@less-x86-batch-sign\endcsname{50--57}
\expandafter\def\csname N@less-x86-batch-verify\endcsname{58--68}
\expandafter\def\csname N@less-x86-compress-all\endcsname{8--20}
\expandafter\def\csname N@less-x86-compress-decaps\endcsname{10--15}
\expandafter\def\csname N@less-x86-compress-encaps\endcsname{15--18}
\expandafter\def\csname N@less-x86-compress-keygen\endcsname{11--20}
\expandafter\def\csname N@less-x86-compress-sign\endcsname{8--11}
\expandafter\def\csname N@less-x86-compress-verify\endcsname{18--19}
\expandafter\def\csname N@less-x86-forms-all\endcsname{-2--8}
\expandafter\def\csname N@less-x86-forms-decaps\endcsname{4--8}
\expandafter\def\csname N@less-x86-forms-encaps\endcsname{-2--4}
\expandafter\def\csname N@less-x86-forms-keygen\endcsname{-1--2}
\expandafter\def\csname N@less-x86-forms-sign\endcsname{0--1}
\expandafter\def\csname N@less-x86-forms-verify\endcsname{0}
\expandafter\def\csname N@less-x86-fusion-all\endcsname{-4--2}
\expandafter\def\csname N@less-x86-fusion-decaps\endcsname{-2--2}
\expandafter\def\csname N@less-x86-fusion-encaps\endcsname{-4--1}
\expandafter\def\csname N@less-x86-fusion-keygen\endcsname{-1--1}
\expandafter\def\csname N@less-x86-fusion-sign\endcsname{0}
\expandafter\def\csname N@less-x86-fusion-verify\endcsname{0--1}
\expandafter\def\csname N@less-x86-narrow-all\endcsname{-2--7}
\expandafter\def\csname N@less-x86-narrow-decaps\endcsname{1--5}
\expandafter\def\csname N@less-x86-narrow-encaps\endcsname{2--7}
\expandafter\def\csname N@less-x86-narrow-keygen\endcsname{-2--7}
\expandafter\def\csname N@less-x86-narrow-sign\endcsname{-2--0}
\expandafter\def\csname N@less-x86-narrow-verify\endcsname{0--4}
\expandafter\def\csname N@less-x86-packing-all\endcsname{-1--15}
\expandafter\def\csname N@less-x86-packing-decaps\endcsname{14--15}
\expandafter\def\csname N@less-x86-packing-encaps\endcsname{7--11}
\expandafter\def\csname N@less-x86-packing-keygen\endcsname{-1--8}
\expandafter\def\csname N@less-x86-packing-sign\endcsname{0}
\expandafter\def\csname N@less-x86-packing-verify\endcsname{-1--0}
\expandafter\def\csname N@less-x86-rows-all\endcsname{0--12}
\expandafter\def\csname N@less-x86-rows-decaps\endcsname{0}
\expandafter\def\csname N@less-x86-rows-encaps\endcsname{0--1}
\expandafter\def\csname N@less-x86-rows-keygen\endcsname{0--12}
\expandafter\def\csname N@less-x86-rows-sign\endcsname{0--2}
\expandafter\def\csname N@less-x86-rows-verify\endcsname{2--7}
\expandafter\def\csname N@less-x86-sparse-all\endcsname{0--10}
\expandafter\def\csname N@less-x86-sparse-decaps\endcsname{0}
\expandafter\def\csname N@less-x86-sparse-encaps\endcsname{0}
\expandafter\def\csname N@less-x86-sparse-keygen\endcsname{0}
\expandafter\def\csname N@less-x86-sparse-sign\endcsname{7--10}
\expandafter\def\csname N@less-x86-sparse-verify\endcsname{0}
\expandafter\def\csname N@less-x86-strips-all\endcsname{9--34}
\expandafter\def\csname N@less-x86-strips-decaps\endcsname{23--32}
\expandafter\def\csname N@less-x86-strips-encaps\endcsname{22--34}
\expandafter\def\csname N@less-x86-strips-keygen\endcsname{13--34}
\expandafter\def\csname N@less-x86-strips-sign\endcsname{19--25}
\expandafter\def\csname N@less-x86-strips-verify\endcsname{9--12}
\expandafter\def\csname N@less-x86-xor3-all\endcsname{0--6}
\expandafter\def\csname N@less-x86-xor3-decaps\endcsname{0--4}
\expandafter\def\csname N@less-x86-xor3-encaps\endcsname{1--4}
\expandafter\def\csname N@less-x86-xor3-keygen\endcsname{2--6}
\expandafter\def\csname N@less-x86-xor3-sign\endcsname{2--4}
\expandafter\def\csname N@less-x86-xor3-verify\endcsname{2--4}
\expandafter\def\csname N@most-a76-asm-decaps\endcsname{15}
\expandafter\def\csname N@most-a76-asm-encaps\endcsname{15}
\expandafter\def\csname N@most-a76-asm-keygen\endcsname{18}
\expandafter\def\csname N@most-a76-asm-sign\endcsname{13}
\expandafter\def\csname N@most-a76-asm-verify\endcsname{17}
\expandafter\def\csname N@most-a76-batch-decaps\endcsname{19}
\expandafter\def\csname N@most-a76-batch-encaps\endcsname{19}
\expandafter\def\csname N@most-a76-batch-keygen\endcsname{19}
\expandafter\def\csname N@most-a76-batch-sign\endcsname{11}
\expandafter\def\csname N@most-a76-batch-verify\endcsname{20}
\expandafter\def\csname N@most-a76-compress-decaps\endcsname{13}
\expandafter\def\csname N@most-a76-compress-encaps\endcsname{15}
\expandafter\def\csname N@most-a76-compress-keygen\endcsname{22}
\expandafter\def\csname N@most-a76-compress-sign\endcsname{10}
\expandafter\def\csname N@most-a76-compress-verify\endcsname{19}
\expandafter\def\csname N@most-a76-forms-decaps\endcsname{5}
\expandafter\def\csname N@most-a76-forms-encaps\endcsname{4}
\expandafter\def\csname N@most-a76-forms-keygen\endcsname{3}
\expandafter\def\csname N@most-a76-forms-sign\endcsname{8}
\expandafter\def\csname N@most-a76-forms-verify\endcsname{4}
\expandafter\def\csname N@most-a76-fusion-decaps\endcsname{-0}
\expandafter\def\csname N@most-a76-fusion-encaps\endcsname{-0}
\expandafter\def\csname N@most-a76-fusion-keygen\endcsname{0}
\expandafter\def\csname N@most-a76-fusion-sign\endcsname{0}
\expandafter\def\csname N@most-a76-fusion-verify\endcsname{0}
\expandafter\def\csname N@most-a76-narrow-decaps\endcsname{11}
\expandafter\def\csname N@most-a76-narrow-encaps\endcsname{9}
\expandafter\def\csname N@most-a76-narrow-keygen\endcsname{8}
\expandafter\def\csname N@most-a76-narrow-sign\endcsname{-0}
\expandafter\def\csname N@most-a76-narrow-verify\endcsname{-0}
\expandafter\def\csname N@most-a76-packing-decaps\endcsname{6}
\expandafter\def\csname N@most-a76-packing-encaps\endcsname{5}
\expandafter\def\csname N@most-a76-packing-keygen\endcsname{5}
\expandafter\def\csname N@most-a76-packing-sign\endcsname{0}
\expandafter\def\csname N@most-a76-packing-verify\endcsname{0}
\expandafter\def\csname N@most-a76-sparse-decaps\endcsname{0}
\expandafter\def\csname N@most-a76-sparse-encaps\endcsname{0}
\expandafter\def\csname N@most-a76-sparse-keygen\endcsname{0}
\expandafter\def\csname N@most-a76-sparse-sign\endcsname{13}
\expandafter\def\csname N@most-a76-sparse-verify\endcsname{0}
\expandafter\def\csname N@most-a76-strips-decaps\endcsname{38}
\expandafter\def\csname N@most-a76-strips-encaps\endcsname{36}
\expandafter\def\csname N@most-a76-strips-keygen\endcsname{32}
\expandafter\def\csname N@most-a76-strips-sign\endcsname{43}
\expandafter\def\csname N@most-a76-strips-verify\endcsname{23}
\expandafter\def\csname N@most-riscv-asm-decaps\endcsname{23}
\expandafter\def\csname N@most-riscv-asm-encaps\endcsname{23}
\expandafter\def\csname N@most-riscv-asm-keygen\endcsname{27}
\expandafter\def\csname N@most-riscv-asm-sign\endcsname{20}
\expandafter\def\csname N@most-riscv-asm-verify\endcsname{26}
\expandafter\def\csname N@most-riscv-compress-decaps\endcsname{13}
\expandafter\def\csname N@most-riscv-compress-encaps\endcsname{15}
\expandafter\def\csname N@most-riscv-compress-keygen\endcsname{20}
\expandafter\def\csname N@most-riscv-compress-sign\endcsname{11}
\expandafter\def\csname N@most-riscv-compress-verify\endcsname{21}
\expandafter\def\csname N@most-riscv-forms-decaps\endcsname{0}
\expandafter\def\csname N@most-riscv-forms-encaps\endcsname{0}
\expandafter\def\csname N@most-riscv-forms-keygen\endcsname{1}
\expandafter\def\csname N@most-riscv-forms-sign\endcsname{2}
\expandafter\def\csname N@most-riscv-forms-verify\endcsname{1}
\expandafter\def\csname N@most-riscv-fusion-decaps\endcsname{1}
\expandafter\def\csname N@most-riscv-fusion-encaps\endcsname{0}
\expandafter\def\csname N@most-riscv-fusion-keygen\endcsname{0}
\expandafter\def\csname N@most-riscv-fusion-sign\endcsname{0}
\expandafter\def\csname N@most-riscv-fusion-verify\endcsname{1}
\expandafter\def\csname N@most-riscv-narrow-decaps\endcsname{5}
\expandafter\def\csname N@most-riscv-narrow-encaps\endcsname{5}
\expandafter\def\csname N@most-riscv-narrow-keygen\endcsname{5}
\expandafter\def\csname N@most-riscv-narrow-sign\endcsname{0}
\expandafter\def\csname N@most-riscv-narrow-verify\endcsname{1}
\expandafter\def\csname N@most-riscv-packing-decaps\endcsname{4}
\expandafter\def\csname N@most-riscv-packing-encaps\endcsname{3}
\expandafter\def\csname N@most-riscv-packing-keygen\endcsname{3}
\expandafter\def\csname N@most-riscv-packing-sign\endcsname{1}
\expandafter\def\csname N@most-riscv-packing-verify\endcsname{-1}
\expandafter\def\csname N@most-riscv-sparse-decaps\endcsname{0}
\expandafter\def\csname N@most-riscv-sparse-encaps\endcsname{0}
\expandafter\def\csname N@most-riscv-sparse-keygen\endcsname{0}
\expandafter\def\csname N@most-riscv-sparse-sign\endcsname{6}
\expandafter\def\csname N@most-riscv-sparse-verify\endcsname{0}
\expandafter\def\csname N@most-riscv-strips-decaps\endcsname{31}
\expandafter\def\csname N@most-riscv-strips-encaps\endcsname{28}
\expandafter\def\csname N@most-riscv-strips-keygen\endcsname{22}
\expandafter\def\csname N@most-riscv-strips-sign\endcsname{38}
\expandafter\def\csname N@most-riscv-strips-verify\endcsname{19}
\expandafter\def\csname N@most-x86-batch-decaps\endcsname{64}
\expandafter\def\csname N@most-x86-batch-encaps\endcsname{64}
\expandafter\def\csname N@most-x86-batch-keygen\endcsname{68}
\expandafter\def\csname N@most-x86-batch-sign\endcsname{57}
\expandafter\def\csname N@most-x86-batch-verify\endcsname{68}
\expandafter\def\csname N@most-x86-compress-decaps\endcsname{15}
\expandafter\def\csname N@most-x86-compress-encaps\endcsname{18}
\expandafter\def\csname N@most-x86-compress-keygen\endcsname{20}
\expandafter\def\csname N@most-x86-compress-sign\endcsname{11}
\expandafter\def\csname N@most-x86-compress-verify\endcsname{19}
\expandafter\def\csname N@most-x86-forms-decaps\endcsname{8}
\expandafter\def\csname N@most-x86-forms-encaps\endcsname{4}
\expandafter\def\csname N@most-x86-forms-keygen\endcsname{2}
\expandafter\def\csname N@most-x86-forms-sign\endcsname{1}
\expandafter\def\csname N@most-x86-forms-verify\endcsname{0}
\expandafter\def\csname N@most-x86-fusion-decaps\endcsname{2}
\expandafter\def\csname N@most-x86-fusion-encaps\endcsname{1}
\expandafter\def\csname N@most-x86-fusion-keygen\endcsname{1}
\expandafter\def\csname N@most-x86-fusion-sign\endcsname{0}
\expandafter\def\csname N@most-x86-fusion-verify\endcsname{1}
\expandafter\def\csname N@most-x86-narrow-decaps\endcsname{5}
\expandafter\def\csname N@most-x86-narrow-encaps\endcsname{7}
\expandafter\def\csname N@most-x86-narrow-keygen\endcsname{7}
\expandafter\def\csname N@most-x86-narrow-sign\endcsname{-0}
\expandafter\def\csname N@most-x86-narrow-verify\endcsname{4}
\expandafter\def\csname N@most-x86-packing-decaps\endcsname{15}
\expandafter\def\csname N@most-x86-packing-encaps\endcsname{11}
\expandafter\def\csname N@most-x86-packing-keygen\endcsname{8}
\expandafter\def\csname N@most-x86-packing-sign\endcsname{-0}
\expandafter\def\csname N@most-x86-packing-verify\endcsname{0}
\expandafter\def\csname N@most-x86-rows-decaps\endcsname{-0}
\expandafter\def\csname N@most-x86-rows-encaps\endcsname{1}
\expandafter\def\csname N@most-x86-rows-keygen\endcsname{12}
\expandafter\def\csname N@most-x86-rows-sign\endcsname{2}
\expandafter\def\csname N@most-x86-rows-verify\endcsname{7}
\expandafter\def\csname N@most-x86-sparse-decaps\endcsname{0}
\expandafter\def\csname N@most-x86-sparse-encaps\endcsname{0}
\expandafter\def\csname N@most-x86-sparse-keygen\endcsname{0}
\expandafter\def\csname N@most-x86-sparse-sign\endcsname{10}
\expandafter\def\csname N@most-x86-sparse-verify\endcsname{0}
\expandafter\def\csname N@most-x86-strips-decaps\endcsname{32}
\expandafter\def\csname N@most-x86-strips-encaps\endcsname{34}
\expandafter\def\csname N@most-x86-strips-keygen\endcsname{34}
\expandafter\def\csname N@most-x86-strips-sign\endcsname{25}
\expandafter\def\csname N@most-x86-strips-verify\endcsname{12}
\expandafter\def\csname N@most-x86-xor3-decaps\endcsname{4}
\expandafter\def\csname N@most-x86-xor3-encaps\endcsname{4}
\expandafter\def\csname N@most-x86-xor3-keygen\endcsname{6}
\expandafter\def\csname N@most-x86-xor3-sign\endcsname{4}
\expandafter\def\csname N@most-x86-xor3-verify\endcsname{4}
\expandafter\def\csname N@ms-a55\endcsname{150}
\expandafter\def\csname N@ms-a76\endcsname{150}
\expandafter\def\csname N@ms-avx2\endcsname{200}
\expandafter\def\csname N@ms-avx512\endcsname{200}
\expandafter\def\csname N@ms-x60\endcsname{200}
\expandafter\def\csname N@rel-a55\endcsname{0.64--0.77}
\expandafter\def\csname N@rel-a55-decaps\endcsname{0.66--0.70}
\expandafter\def\csname N@rel-a55-dsa\endcsname{0.69--0.77}
\expandafter\def\csname N@rel-a55-encaps\endcsname{0.64--0.69}
\expandafter\def\csname N@rel-a55-kem\endcsname{0.64--0.71}
\expandafter\def\csname N@rel-a55-keygen\endcsname{0.67--0.71}
\expandafter\def\csname N@rel-a55-sign\endcsname{0.74--0.77}
\expandafter\def\csname N@rel-a55-verify\endcsname{0.71--0.72}
\expandafter\def\csname N@rel-a76\endcsname{0.61--0.71}
\expandafter\def\csname N@rel-a76-decaps\endcsname{0.67--0.68}
\expandafter\def\csname N@rel-a76-dsa\endcsname{0.61--0.71}
\expandafter\def\csname N@rel-a76-encaps\endcsname{0.65--0.70}
\expandafter\def\csname N@rel-a76-kem\endcsname{0.65--0.71}
\expandafter\def\csname N@rel-a76-keygen\endcsname{0.61--0.71}
\expandafter\def\csname N@rel-a76-sign\endcsname{0.66--0.71}
\expandafter\def\csname N@rel-a76-verify\endcsname{0.63--0.71}
\expandafter\def\csname N@rel-all\endcsname{0.25--0.97}
\expandafter\def\csname N@rel-avx2\endcsname{0.56--0.88}
\expandafter\def\csname N@rel-avx2-decaps\endcsname{0.56--0.63}
\expandafter\def\csname N@rel-avx2-dsa\endcsname{0.81--0.88}
\expandafter\def\csname N@rel-avx2-encaps\endcsname{0.62--0.69}
\expandafter\def\csname N@rel-avx2-kem\endcsname{0.56--0.81}
\expandafter\def\csname N@rel-avx2-keygen\endcsname{0.67--0.87}
\expandafter\def\csname N@rel-avx2-sign\endcsname{0.81--0.84}
\expandafter\def\csname N@rel-avx2-verify\endcsname{0.81--0.88}
\expandafter\def\csname N@rel-avx512\endcsname{0.55--0.97}
\expandafter\def\csname N@rel-avx512-decaps\endcsname{0.55--0.64}
\expandafter\def\csname N@rel-avx512-dsa\endcsname{0.65--0.80}
\expandafter\def\csname N@rel-avx512-encaps\endcsname{0.66--0.75}
\expandafter\def\csname N@rel-avx512-kem\endcsname{0.55--0.97}
\expandafter\def\csname N@rel-avx512-keygen\endcsname{0.70--0.97}
\expandafter\def\csname N@rel-avx512-sign\endcsname{0.65--0.70}
\expandafter\def\csname N@rel-avx512-verify\endcsname{0.70--0.78}
\expandafter\def\csname N@rel-best\endcsname{0.25}
\expandafter\def\csname N@rel-cortex\endcsname{0.61--0.77}
\expandafter\def\csname N@rel-worst\endcsname{0.97}
\expandafter\def\csname N@rel-x60\endcsname{0.25--0.52}
\expandafter\def\csname N@rel-x60-decaps\endcsname{0.49--0.52}
\expandafter\def\csname N@rel-x60-dsa\endcsname{0.25--0.46}
\expandafter\def\csname N@rel-x60-encaps\endcsname{0.45--0.48}
\expandafter\def\csname N@rel-x60-kem\endcsname{0.45--0.52}
\expandafter\def\csname N@rel-x60-keygen\endcsname{0.43--0.49}
\expandafter\def\csname N@rel-x60-sign\endcsname{0.25--0.27}
\expandafter\def\csname N@rel-x60-verify\endcsname{0.40--0.45}
\expandafter\def\csname N@rel-xeon\endcsname{0.55--0.97}
\expandafter\def\csname N@rerun-a55\endcsname{0.6}
\expandafter\def\csname N@rerun-a76\endcsname{0.2}
\expandafter\def\csname N@rerun-avx2\endcsname{4.5}
\expandafter\def\csname N@rerun-avx512\endcsname{3.8}
\expandafter\def\csname N@rerun-x60\endcsname{0.5}
\expandafter\def\csname N@rvvback-x60-kem\endcsname{0.65--0.70}
\expandafter\def\csname N@samples-a55\endcsname{11}
\expandafter\def\csname N@samples-a76\endcsname{11}
\expandafter\def\csname N@samples-avx2\endcsname{15}
\expandafter\def\csname N@samples-avx512\endcsname{15}
\expandafter\def\csname N@samples-x60\endcsname{11}
\expandafter\def\csname N@speedup-a55\endcsname{1.3--1.6}
\expandafter\def\csname N@speedup-a76\endcsname{1.4--1.6}
\expandafter\def\csname N@speedup-all\endcsname{1.0--3.9}
\expandafter\def\csname N@speedup-avx2\endcsname{1.1--1.8}
\expandafter\def\csname N@speedup-avx512\endcsname{1.0--1.8}
\expandafter\def\csname N@speedup-cortex\endcsname{1.3--1.6}
\expandafter\def\csname N@speedup-x60\endcsname{1.9--3.9}
\expandafter\def\csname N@speedup-xeon\endcsname{1.0--1.8}
\expandafter\def\csname N@strips-all\endcsname{1.2--1.5}
\expandafter\def\csname N@total-a76-dsa\endcsname{2.4}
\expandafter\def\csname N@total-a76-kem\endcsname{2.8}
\expandafter\def\csname N@total-all\endcsname{2.0--4.9}
\expandafter\def\csname N@total-riscv-dsa\endcsname{2.0}
\expandafter\def\csname N@total-riscv-kem\endcsname{2.1}
\expandafter\def\csname N@total-x86-dsa\endcsname{4.1}
\expandafter\def\csname N@total-x86-kem\endcsname{4.9}
\expandafter\def\csname N@up-a55\endcsname{0.86--0.96}
\expandafter\def\csname N@up-a55-dsa\endcsname{0.86--0.92}
\expandafter\def\csname N@up-a55-kem\endcsname{0.86--0.96}
\expandafter\def\csname N@up-a76\endcsname{0.89--1.04}
\expandafter\def\csname N@up-a76-dsa\endcsname{0.89--0.99}
\expandafter\def\csname N@up-a76-kem\endcsname{0.91--1.04}
\expandafter\def\csname N@up-all\endcsname{0.25--1.06}
\expandafter\def\csname N@up-avx2\endcsname{0.69--1.06}
\expandafter\def\csname N@up-avx2-dsa\endcsname{0.91--1.06}
\expandafter\def\csname N@up-avx2-kem\endcsname{0.69--0.98}
\expandafter\def\csname N@up-avx512\endcsname{0.42--0.71}
\expandafter\def\csname N@up-avx512-dsa\endcsname{0.43--0.60}
\expandafter\def\csname N@up-avx512-kem\endcsname{0.42--0.71}
\expandafter\def\csname N@up-cortex\endcsname{0.86--1.04}
\expandafter\def\csname N@up-count-all\endcsname{90}
\expandafter\def\csname N@up-count-every-round\endcsname{84}
\expandafter\def\csname N@up-count-faster\endcsname{86}
\expandafter\def\csname N@up-count-mixed-rounds\endcsname{6}
\expandafter\def\csname N@up-count-slower\endcsname{4}
\expandafter\def\csname N@up-faster-a55\endcsname{18}
\expandafter\def\csname N@up-faster-a76\endcsname{16}
\expandafter\def\csname N@up-faster-avx2\endcsname{16}
\expandafter\def\csname N@up-faster-avx512\endcsname{18}
\expandafter\def\csname N@up-faster-x60\endcsname{18}
\expandafter\def\csname N@up-geo-a55-dsa\endcsname{0.89}
\expandafter\def\csname N@up-geo-a55-kem\endcsname{0.90}
\expandafter\def\csname N@up-geo-a76-dsa\endcsname{0.94}
\expandafter\def\csname N@up-geo-a76-kem\endcsname{0.95}
\expandafter\def\csname N@up-geo-avx2-dsa\endcsname{0.97}
\expandafter\def\csname N@up-geo-avx2-kem\endcsname{0.82}
\expandafter\def\csname N@up-geo-avx512-dsa\endcsname{0.52}
\expandafter\def\csname N@up-geo-avx512-kem\endcsname{0.52}
\expandafter\def\csname N@up-geo-x60-dsa\endcsname{0.38}
\expandafter\def\csname N@up-geo-x60-kem\endcsname{0.73}
\expandafter\def\csname N@up-iqr-max-a55\endcsname{0.1}
\expandafter\def\csname N@up-iqr-max-a76\endcsname{0.0}
\expandafter\def\csname N@up-iqr-max-avx2\endcsname{4.1}
\expandafter\def\csname N@up-iqr-max-avx512\endcsname{5.2}
\expandafter\def\csname N@up-iqr-max-x60\endcsname{0.2}
\expandafter\def\csname N@up-iqr-med-a55\endcsname{0.01}
\expandafter\def\csname N@up-iqr-med-a76\endcsname{0.01}
\expandafter\def\csname N@up-iqr-med-avx2\endcsname{1.57}
\expandafter\def\csname N@up-iqr-med-avx512\endcsname{1.18}
\expandafter\def\csname N@up-iqr-med-x60\endcsname{0.08}
\expandafter\def\csname N@up-ms-a55\endcsname{150}
\expandafter\def\csname N@up-ms-a76\endcsname{150}
\expandafter\def\csname N@up-ms-avx2\endcsname{200}
\expandafter\def\csname N@up-ms-avx512\endcsname{200}
\expandafter\def\csname N@up-ms-x60\endcsname{200}
\expandafter\def\csname N@up-over-liboqs-a55-dsa\endcsname{1.23}
\expandafter\def\csname N@up-over-liboqs-a55-kem\endcsname{1.32}
\expandafter\def\csname N@up-over-liboqs-a76-dsa\endcsname{1.41}
\expandafter\def\csname N@up-over-liboqs-a76-kem\endcsname{1.41}
\expandafter\def\csname N@up-over-liboqs-avx2-dsa\endcsname{1.16}
\expandafter\def\csname N@up-over-liboqs-avx2-kem\endcsname{1.23}
\expandafter\def\csname N@up-over-liboqs-avx512-dsa\endcsname{0.73}
\expandafter\def\csname N@up-over-liboqs-avx512-kem\endcsname{0.73}
\expandafter\def\csname N@up-over-liboqs-x60-dsa\endcsname{1.03}
\expandafter\def\csname N@up-over-liboqs-x60-kem\endcsname{1.51}
\expandafter\def\csname N@up-samples-a55\endcsname{11}
\expandafter\def\csname N@up-samples-a76\endcsname{11}
\expandafter\def\csname N@up-samples-avx2\endcsname{15}
\expandafter\def\csname N@up-samples-avx512\endcsname{15}
\expandafter\def\csname N@up-samples-x60\endcsname{11}
\expandafter\def\csname N@up-worst\endcsname{1.06}
\expandafter\def\csname N@up-x60\endcsname{0.25--0.76}
\expandafter\def\csname N@up-x60-dsa\endcsname{0.25--0.48}
\expandafter\def\csname N@up-x60-kem\endcsname{0.72--0.76}
\expandafter\def\csname N@up-xeon\endcsname{0.42--1.06}

%% file: sections/introduction.tex
\section{Introduction}
\label{sec:intro}

In August 2024 NIST standardized the module-lattice schemes ML-KEM
(FIPS~203~\cite{fips203}) and ML-DSA (FIPS~204~\cite{fips204}) as its
primary post-quantum key-encapsulation mechanism and digital signature.
ML-KEM is already deployed at scale in hybrid key exchange for
TLS~1.3~\cite{tlshybrid,cloudflarepq}, and ML-DSA is among the signatures
that CNSA~2.0 approves for signing software and firmware in national
security systems~\cite{cnsa2}, so their speed matters on servers, phones
and embedded boards alike.

That speed is obtained today largely by writing the performance-critical
parts again for every instruction set: AVX2 assembly and intrinsics for
x86-64~\cite{seiler,kyber,dilithium}, NEON assembly for
AArch64~\cite{neonntt}, and separate efforts for RISC-V~\cite{zhangrv}.
liboqs~\cite{oqs,liboqs016} takes its ML-KEM and
ML-DSA from mlkem-native and
mldsa-native~\cite{mlkemnative,mldsanative}, which carry back ends for
AArch64 and x86-64 and, in mlkem-native since version 1.1.0, for the
RISC-V vector extension; liboqs~0.16.0 integrates the first two and runs
portable C on RISC-V. The back ends share their ideas (a number-theoretic
transform with lazy reductions, vectorized rejection sampling, several
Keccak states in parallel) but express them separately, and each must be
tested, reviewed and maintained. A new vector extension, or a core with
different costs, means new back-end work, and a library that integrates
the back ends may lag behind them.

A general-purpose compiler is poorly placed to close this gap from the C
code. The profitable transformations depend on facts that the C code no
longer states directly: that the streams which fill a row of the public
matrix are independent hashes; that a coefficient which was just reduced
is below $q$; that a rejection loop discards one candidate in a thousand
and can be run optimistically; that the hash of a public key can start
before the key is complete. Hand-written libraries encode several of
these by hand; an auto-vectorizer does not find them today. As an
indication: the same schemes lowered by our compiler as scalar loops,
with LLVM's auto-vectorizer enabled, take \N{total-all}\x{} the time of
the code this paper describes, in the geometric mean over a scheme's
operations.

Our approach is to raise the level of the compiler's input instead. \sys{}
describes ML-KEM and ML-DSA in four MLIR~\cite{mlir} dialects whose
operations are the ones the standards are written in: \op{pqc} for the
algorithms and their typed keys, \op{mlwe} for module-lattice sampling,
\op{polymod} for arithmetic in $\Zq[X]/(X^n+1)$, and \op{sha3} for the
FIPS~202 functions. At these levels the facts above are explicit in the
IR, and passes act on them before the code is lowered, through upstream
MLIR dialects, to LLVM. The
transforms, lazy reductions, vectorized samplers and parallel Keccak that
\sys{} emits were developed in hand-written code
(\cref{sec:optimizations,sec:related}). The contribution is the system
that produces them from one description, and its evaluation on three
architectures.

\paragraph{Contributions.}
\begin{itemize}
\item \textbf{A scheme-level representation} (\cref{sec:dialects}): 55
  operations in four dialects that express complete ML-KEM and ML-DSA
  operations, designed so that mistakes the standards make easy (a
  missing transform, a transposed matrix index, a sponge read at the
  wrong offset) are verifier errors, and so that both schemes share the
  layers below the algorithms.
\item \textbf{A shared lowering to vector strips} (\cref{sec:lowering}):
  every ring operation becomes a loop over fixed-width vectors written in
  the upstream \op{vector}, \op{arith} and \op{scf} dialects, with the
  strip width as a pass option, so that LLVM's back ends select the
  instructions for RVV, AVX2, AVX-512 and NEON. What
  remains target-specific is small: eleven switches, two NEON intrinsics, and two
  generators of Keccak assembly.
\item \textbf{Domain-aware optimizations across arithmetic, sampling and
  hashing, including whole-operation scheduling and fusion}
  (\cref{sec:optimizations}): 16-bit arithmetic for ML-KEM with
  reductions delayed by bounds, rejection sampling by vector compression,
  sparse challenge products, a planner that batches independent Keccak
  computations into vector lanes by the target's step costs, row-wise
  hashing of public keys, and fusion of the loops between transforms.
\item \textbf{A measurement of performance portability}
  (\cref{sec:evaluation}) on five platform configurations and against two
  baselines: liboqs~0.16.0 as released, where the median time is lower in
  all \N{count-all} cases (\N{rel-best}\x{} to \N{rel-worst}\x{}), and
  the upstream libraries with all their native back ends, where it is
  lower in \N{up-count-faster} of \N{up-count-all}; with an ablation.
\end{itemize}

%% file: sections/background.tex
\section{Background}
\label{sec:background}

\subsection{ML-KEM and ML-DSA}

Both schemes compute in the ring $\Rq = \Zq[X]/(X^{256}+1)$: ML-KEM with
$q = 3329$, ML-DSA with $q = 8380417$. Both rest on a module-lattice
relation $t = A s + e$, in which the matrix $A \in \Rq^{k \times \ell}$ is
expanded from a public seed $\rho$ and the vectors $s$ and $e$ have small
coefficients (in ML-DSA they are called $s_1$ and $s_2$). The public keys
do not store $t$ as such. An ML-KEM encapsulation key is the 12-bit
encoding of $t$ in the NTT domain, in which the standard also samples $A$
directly, followed by $\rho$. An ML-DSA public key is $\rho$ and $t_1$,
the high-order part of $t$ under Power2Round; the low part $t_0$ stays in
the private key. The parameter sets differ only in the shape of $A$ and a
few small constants: $k = \ell = 2, 3, 4$ for ML-KEM-512/768/1024 and
$(k, \ell) = (4,4), (6,5), (8,7)$ for ML-DSA-44/65/87. Four kinds of
computation make up every operation.

\emph{Hashing.} All symmetric primitives are SHA-3 or SHAKE
functions~\cite{fips202}, each a sequence of calls to the
Keccak-$f[1600]$ permutation on a 200-byte state. Every entry of $A$ is its
own SHAKE128 stream, and every polynomial of $s$ and $e$ its own SHAKE256
stream.

\emph{Sampling.} \emph{Matrix expansion} draws the entries of $A$
uniformly from $\Zq$ by rejection of 12-bit (ML-KEM) or 23-bit (ML-DSA)
candidates; its input is public. \emph{Secrets and errors} come from a
centred binomial distribution without rejection (ML-KEM) or, by rejection
of half-byte candidates, from a small uniform range (ML-DSA); their input
is secret. The \emph{mask} $y$ of an ML-DSA signing attempt is decoded
from a fixed number of SHAKE256 bytes, and the \emph{challenge} is drawn
by SampleInBall, a shuffle that rejects.

\emph{Ring arithmetic.} Products are computed in the domain of the
number-theoretic transform (NTT), where multiplication is coefficient-wise
for ML-DSA, whose transform is complete, and, for ML-KEM, whose modulus
admits only an incomplete transform, 128 products of linear polynomials.
Fast implementations delay modular reductions using
Montgomery~\cite{montgomery} and Barrett~\cite{barrett} arithmetic.

\emph{Encoding.} Polynomials are packed into bytes at widths from 1 to 20
bits per coefficient; ML-KEM also rounds coefficients to fewer bits
(compression), and ML-DSA splits them into high and low parts and encodes
hints.

At the algorithm level, ML-KEM encapsulation and decapsulation follow a
fixed sequence of these steps.
ML-DSA signing is a loop: it samples a mask $y$, computes the commitment
$w = A y$, derives a challenge polynomial $c$ with $\tau \in \{39, 49, 60\}$
coefficients $\pm 1$ and all others zero, and restarts unless $y + c s_1$
and related values pass norm checks~\cite{lyubashevsky}. The expected
number of attempts is 4.36, 5.14 and 3.91 for ML-DSA-44, -65 and
-87~\cite{fips204errata}.

\subsection{Where the time goes}

The number of Keccak permutations in an operation is large. The standard
fixes its minimum, and rejection sampling can add to it. ML-KEM-768 key
generation needs at least 43: one for the seed expansion, 27 for nine
matrix streams of three blocks each (two blocks of SHAKE128 hold only
224 candidates for the 256 coefficients), six for the noise, and nine for the
SHA3-256 hash of the 1184-byte encapsulation key; about 7\% of seeds need
more. ML-DSA-87 key generation typically requires between 316 and 331
Keccak permutations. Timer-based
sampling profiles of our own builds that hash one state at a time, taken
on the X60 and the Xeon, attribute between half and three quarters of
every operation except signing to the permutation (about 40--55\% for
signing). An implementation therefore lives or dies by how it organizes
its hashing: how many states advance per permutation call, and how much
of the hashing can run side by side. The remainder is split between
sampling, the transforms and products, and the encodings, none of which
is negligible once the hashing is fast.

\subsection{MLIR}

MLIR~\cite{mlir} is the multi-level intermediate representation of the LLVM
project~\cite{llvm}. Its unit of extension is the \emph{dialect}: a
namespace of operations, types and attributes with verifiers, which
coexists with other dialects in one module. Compilation is a sequence of
passes that replace operations of higher dialects by operations of lower
ones until only the LLVM dialect remains. We build on the upstream dialects
\op{tensor} (immutable arrays), \op{scf} (structured loops and
conditionals), \op{arith}, \op{vector} (fixed-length vectors with
shuffles and masked transfers~\cite{mlirvector}), \op{memref} (buffers)
and \op{func}, and on one-shot bufferization~\cite{mlirbufferization},
which turns tensor values into buffers while avoiding copies. \sys{} is an out-of-tree project against LLVM~22; it adds
dialects and passes and changes nothing in LLVM itself.

%% file: sections/dialects.tex
\section{The Dialect Stack}
\label{sec:dialects}

\begin{table}[t]
\centering
\small
\caption{The four dialects. Both schemes, and all six parameter sets, share
every layer below \op{pqc}.}
\label{tab:dialects}
\begin{tabular}{@{}lrL{0.7\columnwidth}@{}}
\toprule
Dialect & Ops & Contents \\
\midrule
\op{pqc} & 16 & Algorithms of FIPS 203 and 204 on typed keys, ciphertexts
  and signatures: \op{mlkem.keygen}, \op{encaps}, \op{decaps};
  \op{mldsa.keygen}, \op{sign}, \op{verify}; the K-PKE core, key checks,
  expanded keys \\
\op{mlwe} & 5 & Seed expansion and sampling: \op{expand\_matrix},
  \op{sample\_uniform}, \op{sample\_cbd}, \op{sample\_bounded},
  \op{sample\_in\_ball} \\
\op{polymod} & 27 & Arithmetic in $\Zq[X]/(X^n+1)$ and its encodings:
  \op{ntt}, \op{intt}, \op{mul}, \op{matvec}, \op{dot}, \op{add},
  \op{compress}, \op{pack}, \op{decompose}, \op{make\_hint},
  \op{sparse\_mul}, \ldots \\
\op{sha3} & 7 & FIPS 202: \op{digest}, \op{xof}, \op{batch}; the
  incremental sponge \op{absorb}, \op{block}, \op{permute}, \op{resume} \\
\bottomrule
\end{tabular}
\end{table}

\Cref{tab:dialects} lists the dialects. The layering follows the standards:
FIPS~203 and FIPS~204 are themselves written as algorithms over samplers,
ring arithmetic and hash functions. \Cref{fig:ir} shows ML-KEM-768 key
generation at the two upper levels. This section explains the design
decisions that carry the rest of the paper; the common thread is that a
property the lowering needs, or an error the standards make easy, should be
a property of the IR rather than of the code that produces it.

\begin{figure*}[t]
\begin{minipage}[t]{0.47\textwidth}
\begin{lstlisting}
// (a) Algorithm level: the input.
%ek, %dk = pqc.mlkem.keygen seed(%dz : tensor<64xi8>)
  : !pqc.mlkem.ek<mlkem768>, !pqc.mlkem.dk<mlkem768>

// (b) After pqc-expand-mlkem and pqc-expand-kpke.
#kem = #polymod.ring<degree = 256, modulus = 3329>
!c = !polymod.poly<#kem, coeff>
!n = !polymod.poly<#kem, ntt>
%g  = sha3.digest sha3_512 %dk3 : tensor<33xi8>
                               -> tensor<64xi8>
%A  = mlwe.expand_matrix %rho
        : tensor<32xi8> -> tensor<3x3x!n>
%b0 = sha3.xof shake256 %sigma_0
        : tensor<33xi8> -> tensor<128xi8>
%s0 = mlwe.sample_cbd %b0 eta(2)
        : tensor<128xi8> -> !c
// ... five more noise polynomials, nonces 1 to 5
%sh = polymod.ntt %s : tensor<3x!c> -> tensor<3x!n>
%eh = polymod.ntt %e : tensor<3x!c> -> tensor<3x!n>
%as = polymod.matvec %A, %sh
        : tensor<3x3x!n>, tensor<3x!n> -> tensor<3x!n>
%t  = polymod.add %as, %eh : tensor<3x!n>
%tb = polymod.pack %t bits(12)
        : tensor<3x!n> -> tensor<1152xi8>
%h  = sha3.digest sha3_256 %ekb
        : tensor<1184xi8> -> tensor<32xi8>
%ek = pqc.from_bytes %ekb
        : tensor<1184xi8> -> !pqc.mlkem.ek<mlkem768>
\end{lstlisting}
\end{minipage}\hfill
\begin{minipage}[t]{0.5\textwidth}
\begin{lstlisting}
// (c) polymod.compress bits(10) as a vector strip loop:
// 16 coefficients of 16 bits per iteration, no division.
%r = scf.for %i = %c0 to %c256 step %c16
       iter_args(%out = %empty) -> (tensor<256xi16>) {
  %x  = vector.transfer_read %in[%i], %pad
          : tensor<256xi16>, vector<16xi16>
  %x4 = arith.shli %x, %c4 : vector<16xi16>
  // %e is the quotient or one less (%m = 1259)
  %lo, %e = arith.mului_extended %x4, %m : vector<16xi16>
  %xd = arith.shli %x, %c10 : vector<16xi16>
  %eq = arith.muli %e, %q : vector<16xi16>
  %rm = arith.subi %xd, %eq : vector<16xi16>
  // two comparisons settle the rounding
  %g1 = arith.cmpi uge, %rm, %c1665 : vector<16xi16>
  %b1 = arith.extui %g1 : vector<16xi1> to vector<16xi16>
  %s1 = arith.addi %e, %b1 : vector<16xi16>
  %g2 = arith.cmpi uge, %rm, %c4994 : vector<16xi16>
  %b2 = arith.extui %g2 : vector<16xi1> to vector<16xi16>
  %s2 = arith.addi %s1, %b2 : vector<16xi16>
  %y  = arith.andi %s2, %c1023 : vector<16xi16>
  %w  = vector.transfer_write %y, %out[%i]
          : vector<16xi16>, tensor<256xi16>
  scf.yield %w : tensor<256xi16>
}
\end{lstlisting}
\end{minipage}
\caption{ML-KEM-768 key generation in \sys{}. (a) The algorithm-level
operation. (b) Its expansion onto \op{mlwe}, \op{polymod} and \op{sha3},
abridged from the compiler's output: byte slicing and the assembly of
the decapsulation key are omitted, values are
renamed, and \op{!c} and \op{!n} abbreviate the two polynomial types.
(c) One ring operation after the strip lowering of \cref{sec:lowering},
with values renamed and constants named by their values.}
\label{fig:ir}
\end{figure*}

\subsection{\texorpdfstring{\op{pqc}}{pqc}: algorithms and typed values}

Keys, ciphertexts and signatures are opaque types parameterized by their
parameter set, such as \op{!pqc.mlkem.ek<mlkem768>}, so that mixing
parameter sets is a verifier error. Byte strings are \op{tensor<?xi8>}
values. Each operation is one algorithm of a standard.

Randomness is explicit: every operation that samples entropy takes it as
an optional operand. With a seed it is a pure function, which lets
known-answer tests run through the ordinary pipeline; without one it
reports a write to a randomness resource, which stops
common-subexpression elimination from merging two key generations.

\subsection{\texorpdfstring{\op{polymod}}{polymod}: one ring family}

The ring is an attribute, \op{\#polymod.ring<degree, modulus>}, and a
polynomial type names its ring and its \emph{domain}: \op{coeff} or
\op{ntt}. Putting the domain in the type makes a missing or doubled
transform a type error: \op{polymod.mul} accepts only \op{ntt} operands.
Vectors and matrices over the ring are ordinary tensors of polynomials, so
shape checking and slicing come from upstream.

The transform is defined by the ring rather than configured. The
attribute accepts a power-of-two degree $n$ and an odd prime $q$ with
$n \mid q - 1$. If $2^e$ is the largest power of two dividing $q-1$,
$X^n + 1$ splits into $m = \min(n, 2^{e-1})$ factors of degree 1 or 2:
128 quadratic factors for ML-KEM and 256 linear ones for ML-DSA.
\op{polymod.ntt} is defined with $\zeta$ the smallest element of order
$2m$ (17 and 1753, the roots the two standards name), the $i$-th factor
being $X^{n/m} - \zeta^{2\,\mathrm{brv}(i)+1}$, and the inverse scaled by
$m^{-1}$. A value of domain \op{ntt} holds the residues modulo the
factors in that order as canonical elements of $\Zq$: Montgomery form is
no part of the semantics, \op{polymod.mul} is the ring product, and
scaled representations exist only inside a lowering
(\cref{sec:strips}). For the two standard rings this definition coincides
with the transforms of FIPS~203 and FIPS~204, which the tests of
\cref{sec:correctness} establish.

The remaining operations are the standards' auxiliary functions, each
stated once for any ring and width: packing, compression, the
decompositions of ML-DSA, hints, norms. Operations with a rejection
condition return it as a value: \op{unpack\_hint} yields the hint and a
flag for well-formedness.

\subsection{\texorpdfstring{\op{sha3}}{sha3}: the sponge as a value}

\op{sha3.digest} and \op{sha3.xof} cover every use whose output length is
known, and that length is the result type. Rejection samplers read until
they have enough, and for them the dialect has an incremental interface
whose state is an SSA value: \op{absorb} takes the complete input and
returns a state, \op{block} reads one block of output from a state, and
\op{permute} maps a state to the next one. Because \op{permute} consumes
and produces values, the dialect is free of side effects, and a state can be
carried through a loop like any other value.

Output is read a whole block at a time. A byte-granular squeeze would make
the state carry an offset into the current block, and an offset cannot be
known at compile time once the state crosses a loop iteration. With whole
blocks, ``at a block boundary'' is an invariant of the state type, and
every offset within a block is a variable of the sampler that reads it.
The samplers that read incrementally need no more. Uniform sampling
reads SHAKE128, whose block of 168 bytes is 56 groups of three, so no
group straddles a boundary. ML-DSA's bounded sampler reads SHAKE256, with
blocks of 136 bytes, one byte at a time. SampleInBall takes eight sign
bytes from the first block and then one byte per draw at a
data-dependent position, which its loops carry as an index beside the
state. The other consumers (the centred binomial sampler, whose
three-byte groups for $\eta = 3$ do cross a block boundary, and ML-DSA's
mask) take the output of a \op{sha3.xof} of fixed length as a flat byte
tensor.

Two further operations exist for the optimizations of
\cref{sec:keccak}: \op{sha3.batch} groups several independent hash
computations, and \op{sha3.resume} continues a stream from a saved state.

\subsection{\texorpdfstring{\op{mlwe}}{mlwe}: sampling}

\op{mlwe} turns seeds into the matrix and the small vectors, and is the
reason the two lower dialects never refer to each other.
\op{mlwe.sample\_uniform} takes no parameters: the rule ``read three bytes
as a 24-bit word, take as many candidates of $\lceil \log_2 q \rceil$ bits
as fit, reject those not below $q$'' is at once the uniform sampler of
FIPS~203 (two 12-bit candidates) and that of FIPS~204 (one 23-bit
candidate); the known-answer tests of both samplers run through this one
rule.
\op{mlwe.expand\_matrix} exists to fix one convention in one tested place:
both standards hash the column index before the row index, and both are
easy to transpose by accident.

The rule for what becomes an operation is whether anything is rejected. The
challenge sampler of ML-DSA rejects and consumes its stream at a
data-dependent offset, so it is \op{mlwe.sample\_in\_ball}; the mask
sampler rejects nothing, so it is a \op{sha3.xof} followed by a
\op{polymod.unpack\_signed}, and \op{mlwe} never hears of it.

%% file: sections/lowering.tex
\section{Lowering}
\label{sec:lowering}

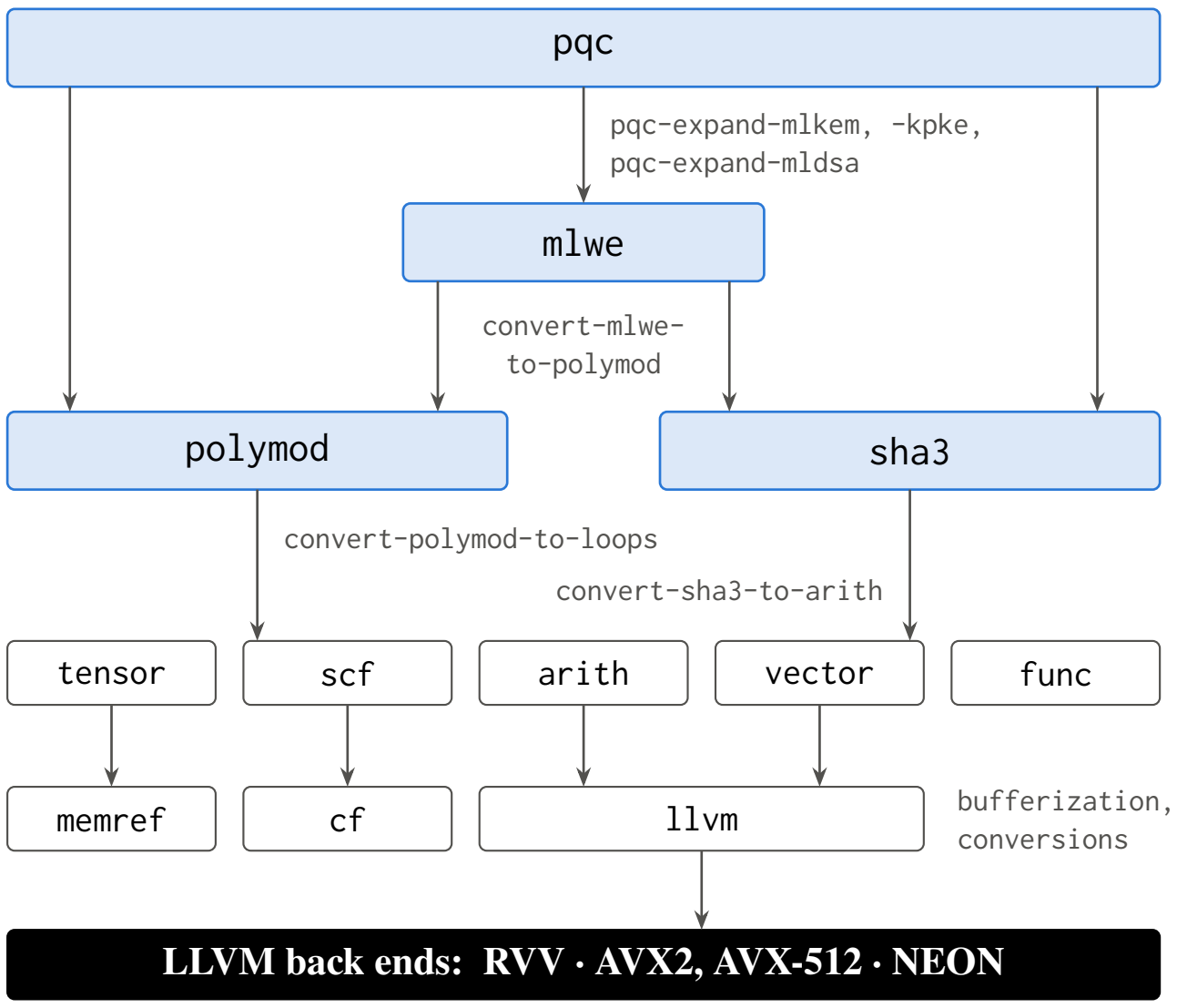
\begin{figure}[t]
\centering
\resizebox{\columnwidth}{!}{%
\begin{tikzpicture}[x=1cm,y=1cm,
  new/.style={draw=accent,fill=newdialect,rounded corners=1.5pt,line width=0.5pt,
    font=\ttfamily\small,minimum height=0.56cm,inner sep=1pt},
  up/.style={draw=muted,fill=white,rounded corners=1.5pt,line width=0.4pt,
    font=\ttfamily\footnotesize,minimum height=0.46cm,inner sep=1pt},
  low/.style={-{Stealth[length=4pt]},line width=0.5pt,draw=muted},
  pass/.style={font=\ttfamily\fontsize{6.8}{7.8}\selectfont,text=muted,inner sep=1pt,align=left}]
% new dialects
\node[new,minimum width=8.3cm] (pqc) at (4.15,7.0) {pqc};
\node[new,minimum width=2.6cm] (mlwe) at (4.15,5.6) {mlwe};
\node[new,minimum width=3.6cm] (poly) at (1.8,4.1) {polymod};
\node[new,minimum width=3.6cm] (sha) at (6.5,4.1) {sha3};
% upstream dialects
\foreach \name/\pos in {tensor/0.75,scf/2.45,arith/4.15,vector/5.85,func/7.55}
  \node[up,minimum width=1.5cm] (\name) at (\pos,2.5) {\name};
\node[up,minimum width=1.5cm] (memref) at (0.75,1.45) {memref};
\node[up,minimum width=1.5cm] (cf) at (2.45,1.45) {cf};
\node[up,minimum width=3.2cm] (llvm) at (5.0,1.45) {llvm};
\node[draw=black,fill=black,text=white,rounded corners=1.5pt,font=\footnotesize\bfseries,
  minimum height=0.5cm,minimum width=8.3cm] (targets) at (4.15,0.4)
  {LLVM back ends:\enspace RVV \textperiodcentered{} AVX2, AVX-512 \textperiodcentered{} NEON};
% lowerings
\draw[low] (0.45,6.72) -- (0.45,4.38);
\draw[low] (4.15,6.72) -- (4.15,5.88);
\draw[low] (7.85,6.72) -- (7.85,4.38);
\draw[low] (3.1,5.32) -- (3.1,4.38);
\draw[low] (5.2,5.32) -- (5.2,4.38);
\draw[low] (1.8,3.82) -- (1.8,2.73);
\draw[low] (6.5,3.82) -- (6.5,2.73);
\draw[low] (0.75,2.27) -- (0.75,1.68);
\draw[low] (2.45,2.27) -- (2.45,1.68);
\draw[low] (4.15,2.27) -- (4.15,1.68);
\draw[low] (5.85,2.27) -- (5.85,1.68);
\draw[low] (5.0,1.22) -- (5.0,0.65);
% passes
\node[pass,anchor=west] at (4.3,6.3) {pqc-expand-mlkem, -kpke,\\pqc-expand-mldsa};
\node[pass,anchor=center,align=center] at (4.15,4.85) {convert-mlwe-\\to-polymod};
\node[pass,anchor=west] at (1.95,3.45) {convert-polymod-to-loops};
\node[pass,anchor=east] at (6.35,3.1) {convert-sha3-to-arith};
\node[pass,anchor=west] at (6.8,1.45) {bufferization,\\conversions};
\end{tikzpicture}}
\caption{The dialects of \sys{} (shaded) on top of upstream MLIR dialects
(white), with the passes that lower between them. Passes that transform
within a level (batching, outlining, fusion) are not shown.}
\label{fig:stack}
\end{figure}

\Cref{fig:stack} shows the path from the algorithms to machine code. The
input for one parameter set is about 90 lines of MLIR: its API entry points
written with \op{pqc} operations. Expansion passes replace each algorithm
by its steps over the three lower dialects (\cref{fig:ir}b). From there the
pipeline has four stages.

\subsection{Kernels}

The pass \pass{pqc-outline-kernels} emits each distinct ring, sampling and
hash operation once as a function, a \emph{kernel}, and calls it. Kernels
are what the later passes optimize and what a profile shows. Chains of
ring operations with single uses can be outlined together, which lets
their loops be fused later (\cref{sec:arith}). The six parameter sets are
linked into one LLVM module, so the kernels they have in common exist
once in a library.

\subsection{Vector strips}
\label{sec:strips}

A polynomial is 256 coefficients. The pass
\pass{convert-polymod-to-loops} lowers each ring operation to an
\op{scf.for} loop that advances $L$ coefficients per iteration and whose body works on \op{vector<$L$\,x\,i$W$>} values, read
and written with \op{vector.transfer\_read} and \op{transfer\_write}
(\cref{fig:ir}c). We call one iteration's worth of coefficients a
\emph{strip}. $L$ is an option of the pass; the lane width $W$ follows from
the ring and the operation.

The form is chosen for what LLVM's back ends do with it. A strip of
8~$\times$~32 bits is one AVX2 or 256-bit RVV register and two NEON
registers; with $L = 16$ it is one AVX-512 register. Everything in the body
is a fixed-length vector operation for which LLVM has patterns on all three
architectures, so instruction selection, register allocation and scheduling
remain LLVM's work; the pass names no target instruction apart from two
NEON intrinsics (\cref{sec:targets}). Scalar loops left to the
auto-vectorizer, the baseline of \cref{sec:ablation}, are
\N{strips-all}\x{} slower.

\paragraph{Transforms.} The NTT is where the strip form needs care, because
the distance between the two coefficients of a butterfly shrinks from 128
to 2 over the seven layers of ML-KEM's incomplete transform and from 128
to 1 over the eight layers of ML-DSA's. Outer layers, where the distance is at least $L$,
pair whole strips; up to three such layers are merged into one pass over
memory so that a group of strips stays in registers for all three. For the
inner layers both operands of a butterfly lie in one or two strips, and the
pass emits shuffles that bring them into corresponding lanes and back.
Butterflies multiply by constants with signed Montgomery multiplications,
$R = 2^{16}$ on 16-bit lanes (centred constants) and $2^{32}$ on 32-bit
lanes; either accepts any value of its lane and returns one in $(-q, q)$,
so only sums and differences need bounding. Between kernels coefficients
are canonical, in $[0, q)$, and nothing stays in Montgomery form past an
operation, except an ML-DSA product that feeds only an inverse transform.
Reductions are delayed using worst-case bounds computed when the code is
generated: one magnitude per layer, checked against the lane width, not
an interval analysis of individual values. A forward layer grows a
coefficient by less than $q$, so ML-KEM's seven layers on 16-bit lanes
stay below $8q = 26632 < 2^{15}$ and only the last layer reduces; in the
inverse transform sums double per layer, and the plan Barrett-reduces the
sums of two of the seven layers. On 32-bit lanes neither transform
reduces before its end ($9q < 2^{30}$ forward and $256q < 2^{31}$ inverse
for ML-DSA), and the final scaling of the inverse is folded into the
twiddle factors of the last layer's differences, which saves half of the
final multiplications.

\paragraph{Bounds across operations.} The coefficient-wise operations
rely on the same invariant rather than on knowledge about single values:
every polynomial that crosses a kernel boundary is canonical, apart from
the scaled ML-DSA product above, whose only consumer is the inverse
transform that expects it. A canonical polynomial
therefore needs no reduction before it is packed, a sum of two needs one
conditional subtraction rather than a division, and unsigned fields
narrower than $\log_2 q$ bits need nothing when they are decoded. Decoding
12-bit fields subtracts $q$ once, which is a complete reduction of a
12-bit value.

\subsection{Sampling and hashing}

The pass \pass{convert-mlwe-to-polymod} lowers the samplers onto \op{sha3}
and vector code (\cref{sec:sampling}); rejection samplers become an
\op{scf.while} that carries the sponge state and the count of accepted
coefficients. The pass \pass{convert-sha3-to-arith} lowers the hash
operations to the
Keccak-$f[1600]$ permutation over 64-bit lanes and the sponge logic around
it. The permutation is itself a kernel: \op{@\_\_keccak\_f1600} for one
state and \op{@\_\_keccak\_f1600\_x$W$} for $W$ states held in the lanes of
\op{vector<$W$\,x\,i64>} values (\cref{sec:keccak}).

\subsection{Buffers}

The result so far is value-semantic: tensors, vectors and structured
control flow. One-shot bufferization turns it into code on buffers, and a
few domain passes around it remove what a general pipeline would leave. A
kernel computes its result directly in the caller's buffer, including a
slice such as one polynomial of a key. Kernel arguments are declared
contiguous at any offset, since the default dynamic layout would turn
every vector transfer into element-wise accesses. A row of the matrix is
sampled right before the product that consumes it, so that its buffer
can be reused. Temporaries that are never live together share one
buffer, buffers allocated in a loop are hoisted, and buffers of static
size are placed on the stack. The generated code for ML-KEM and for all
key generation calls no allocator.

After bufferization the standard conversions produce the LLVM dialect and
LLVM IR, which Clang compiles at \op{-O3} for the target. A C runtime of
about 600 lines wraps the kernels in a byte-pointer API that validates
lengths, performs the input checks of FIPS~203 (the modulus check of an
encapsulation key, the hash check of a decapsulation key) on every call,
and supplies randomness. The modulus check compares the 12-bit fields of
the encoded key with $q$ on the bytes and rejects the key before
encapsulation decodes it, so the subtraction of $q$ in the decoder never
sees a non-canonical field of a key that was accepted.

\subsection{What depends on the target}
\label{sec:targets}

\begin{table}[t]
\centering
\small
\setlength{\tabcolsep}{2.6pt}
\caption{Every choice the driver makes from the target. Each is a switch of
a pass; all other lowering is identical on every target. ``Table'' is a
byte-table lookup (\op{pshufb}, \op{tbl}).}
\label{tab:targets}
\begin{tabular}{@{}L{0.3\columnwidth}ccccc@{}}
\toprule
 & \multicolumn{3}{c}{x86-64} & & \\
\cmidrule(lr){2-4}
Choice & 512 & AVX2 & SSE2 & RVV & NEON \\
\midrule
Keccak states per batch & 8 & 4 & 2 & 1 & 1 or 4$^{\,a}$ \\
Row-wise hashing & yes & yes & yes & -- & with 4 \\
Keccak rounds & loop & loop & loop & unrolled & unrolled \\
Scalar Keccak emitted as assembly & -- & -- & -- & yes & yes \\
Three-input logic & yes & -- & -- & -- & -- \\
Sampler compression & instr. & table & scalar & instr. & table \\
ML-DSA strip width & 16 & 8 & 8 & 8 & 8 \\
16-bit product reductions (ML-KEM) & yes & yes & yes & -- & -- \\
High halves by doubling multiply & -- & -- & -- & -- & yes \\
64-bit sums (ML-DSA) by & pairs & pairs & pairs & extend & extend \\
Step costs for the batch plan & \multicolumn{3}{c}{Xeon} & -- & A76 \\
\bottomrule
\end{tabular}

\smallskip
{\footnotesize\raggedright $^{a}$ Both sets of kernels are built; the
runtime chooses per core (\cref{sec:keccak}).\par}
\end{table}

The
description of the schemes, the expansion of the algorithms and the
dialects are independent of the target. The lowering passes are shared
and configured: \cref{tab:targets} lists every choice. A build driver sets eleven switches from the target triple and,
for x86-64, the instruction-set level; each selects between forms of one
lowering that compute the same values, and each default was chosen by
measurement on the target (\cref{sec:optimizations}).

In two places LLVM's output was far enough from what the core can do that
the compiler emits assembly itself: the single-state Keccak permutation for
RV64 and AArch64, and the four-state permutation for AArch64
(\cref{sec:keccak}). These are passes of the compiler that generate and
check the code. The AArch64 lowering additionally calls two NEON
intrinsics for one multiply form (\cref{sec:arith}), and the runtime
library reads the core type to choose between two sets of kernels.

By size, the two assembly generators are about 1,090 of the compiler's
15,400 lines of C++, and about 200 of the 3,170 lines of the strip
lowering are reachable only through a switch set per target.

%% file: sections/optimizations.tex
\section{Optimizations}
\label{sec:optimizations}

Each optimization below uses a fact that is explicit at one of the dialect
levels and that a C compiler would have to rediscover. The
underlying techniques (vectorized
NTTs~\cite{seiler,neonntt}, vectorized rejection
sampling~\cite{gueron,zhengavx512}, several Keccak states per
permutation call~\cite{xkcp,hybridkeccak} and shifted additions for the
sparse challenge~\cite{pspm}) are established in hand-written code; the
dialects derive their combination from one description for
every target. We group the optimizations by dialect. Effects quoted here are for
whole operations, as the time saved against the build without the
optimization; \cref{sec:ablation} gives the full ablation.

\subsection{Ring arithmetic}
\label{sec:arith}

\paragraph{16-bit lanes for ML-KEM.} ML-KEM's modulus fits in 12 bits. With
this option coefficients are stored in 16 bits between kernels and the
transforms run on 16-bit lanes, sixteen to a 256-bit register, with the
reductions planned from the bounds of \cref{sec:strips}. ML-DSA,
whose modulus has 23 bits, keeps 32-bit lanes.

\paragraph{Multiply forms.} A Montgomery step needs the high half of a
product, and what the instruction sets offer for it differs. Switches of the
lowering cover the cases; all produce the same values.
\begin{itemize}
\item x86 has a 16-bit high multiply but no 32-bit one. ML-KEM's products
  are therefore formed on 16-bit words, summed in 32-bit lanes in the shape
  that LLVM selects \op{pmaddwd} for, and reduced with 16-bit Montgomery
  steps; a sum of $2k$ products of canonical coefficients stays below
  $q \cdot 2^{15}$ for $k \le 4$, which the lowering checks. RVV has a
  32-bit high multiply and keeps the 32-bit form.
\item A row of ML-DSA's matrix times a vector is a sum of up to seven
  products, accumulated as 64-bit integers and reduced once per
  coefficient (the sum is below $2^{49}$, and one Montgomery reduction
  accepts any sum below $q \cdot 2^{31}$). The \emph{extend} form is the
  widening multiply-add of NEON (\op{smlal}) and RVV (\op{vwmacc}); the
  \emph{pairs} form multiplies even and odd lanes in place, which is
  \op{pmuldq} on x86.
\item LLVM builds the high half of a 32-bit product on NEON from two
  widening multiplies and an unzip. On AArch64 a Montgomery step instead
  uses the doubling multiply \op{sqdmulh} and the halving subtraction
  \op{shsub}, four instructions instead of eight, as proposed by Becker
  et al.~\cite{neonntt}; a transform takes 13\% less time on the
  Cortex-A76.
\end{itemize}

\paragraph{16-bit packing.} Between the transforms, ML-KEM adds, subtracts,
compresses and encodes polynomials. The standard defines
$\mathrm{Compress}_d(x) = \lceil 2^d x / q \rfloor \bmod 2^d$, and the
direct lowering widens to 32 bits and divides by $q$. On 16-bit lanes the
pass instead takes $E$, the high half of $(2^a x) \cdot m$ with
$m = \lfloor 2^{d+16-a} / q \rfloor$, where the shift $a = 4$ uses the
lane's spare bits. $E$ is the quotient
$\lfloor 2^d x / q \rfloor$ or one less; the remainder
$r = 2^d x - E q$ is then below $2q$ and exact modulo $2^{16}$, and the
rounded result is $E + [r \ge q - h] + [r \ge 2q - h]$ with
$h = (q-1)/2$, taken modulo $2^d$ (\cref{fig:ir}c). The formula assumes
$0 \le x < q$; we checked it against the definition for every such $x$
and the five widths the standard uses. Decompression is one rounded 16-bit
product. The byte encodings place the two bytes of each field in its lane
with one byte shuffle (a second one brings the third byte of an 11-bit
field), and decoding 12 bits subtracts $q$ once.

All of these loops run over the coefficients with the same vector type, so
a pass that fuses a strip loop into its consumer merges a whole chain: a
ciphertext polynomial is decoded, decompressed, added, compressed and
encoded in one loop. Decapsulation takes
\N{less-x86-packing-decaps}\% less time with AVX-512 and
\N{less-a76-packing-decaps}\% less on the Cortex-A76.

\paragraph{Sparse challenge products.} Every signing attempt of ML-DSA
multiplies the challenge $c$ by the secret vectors $s_1$, $s_2$ and $t_0$.
Through the NTT that is a product and an inverse transform per polynomial.
But $c$ has only $\tau \le 60$ non-zero coefficients, each $\pm 1$, so
$c \cdot s$ is a sum of $\tau$ negacyclic shifts of $s$, which
hand-written code exploits for the small secrets~\cite{pspm}. Three \op{polymod}
operations express this: \op{sparse\_offsets} finds the positions,
\op{shift\_table} lays a secret out once, outside the signing loop, as
$-s, s, -s$ so that
every signed shift is a contiguous window, and \op{sparse\_mul} adds up
the windows at the width of the table: 8 bits for $s_1$ and $s_2$, whose
coefficients are at most $\eta$ in absolute value, and 16 bits for $t_0$.
As many windows are added as cannot overflow that width
($\lfloor 127/\eta \rfloor$ for the 8-bit tables) before the partial sum
is widened; ML-DSA-65, with $\tau\eta = 196$, needs two partial sums. No
vector instruction beyond addition is involved, and the scalar lowering
profits as well. Signing takes
\N{less-a76-sparse-sign}\% less time on the Cortex-A76,
\N{less-x86-sparse-sign}\% with AVX-512 and \N{less-riscv-sparse-sign}\% on
the X60, whose unaligned vector loads are slow.

\subsection{Sampling}
\label{sec:sampling}

\paragraph{Compress sampling.} Written as scalar code, a rejection sampler
is a branch per candidate that is hard to predict (ML-KEM rejects 19\% of
its candidates, ML-DSA's secret sampler up to 44\%) and a store whose
position depends on all earlier outcomes, which LLVM's auto-vectorizer
does not handle. On strips it is three steps: compare a vector of
candidates with $q$, \emph{compress} the accepted lanes to the front, and
store the vector at the current output position, which then advances by
the number of accepted lanes. Compression keeps the accepted candidates in stream order, so the output
is the one the standard defines. A full-vector store may reach past the
accepted lanes; it is kept inside the polynomial by a masked store for
the last strips where compression is an instruction, and by a strip of
padding that is cut off at the end where it is a table lookup. A strip
always divides the block of the stream, candidates left over when the
polynomial is full are discarded, and a sampler that has too few after
the blocks squeezed in advance continues block by block.
Compression is one instruction on AVX-512
and RVV, reached through LLVM's target-independent compress intrinsic.
Where there is none but a byte-table lookup exists (\op{pshufb} on AVX2,
\op{tbl} on NEON), the pass compresses sixteen bytes at a time with the
byte order read from a table indexed by the comparison mask, as
hand-written AVX2 samplers do~\cite{gueron}. The three-byte groups of the stream reach their lanes
through one byte shuffle and a bitcast. This is the largest gain outside
hashing: $+$\N{compress-all}\% in speed on the geometric mean of both
schemes on all three architectures.

The same lowering serves matrix expansion and ML-DSA's sampler for
$s_1$ and $s_2$.

\paragraph{Optimistic blocks.} ML-DSA's matrix sampler rejects a 23-bit
candidate with probability $(2^{23}-q)/2^{23} \approx 2^{-10}$, so a block
of 56 candidates contains nothing to reject with probability
$(1 - 2^{-10})^{56} \approx 0.947$: nineteen blocks in twenty. A block is
therefore first written out as it is, strip by strip, while a running
maximum of its candidates is kept per lane; the compressing path runs
again on the block if that maximum is $q$ or more, or if a strip has
room for only part of it, which happens in the last block after a
rejection in an earlier one (together 8.7\% of blocks in a simulation
of the emitted logic). Without a rejection the count stays on the
strips' grid: four blocks fill 224 coefficients, the first 32 candidates
of the fifth fill the rest, and its remaining strips are skipped. An
optimistic store is a whole strip inside the polynomial and needs no
padding. ML-KEM does not use this
path. Key generation and verification take 3--9\% less time on every
target.

\paragraph{Narrow lanes.} The half-byte candidates of ML-DSA's secret
sampler stay bytes until they are compressed, four times as many to a
register. The centred binomial sampler of ML-KEM sums the bits of all fields
of a group of bytes in parallel.

\subsection{Hashing}
\label{sec:keccak}

\paragraph{Batched Keccak.} That the SHAKE streams of an operation are
independent is plain in SSA form: none takes another's output as input.
The pass \pass{pqc-batch-xof} gathers such computations into \op{sha3.batch}
operations. Within a basic block, a hash of static length joins the batch
of an earlier one if it does not depend on any member through its uses and
if everything its message is computed from is free of side effects and can
be moved above the batch. Members may use different functions and lengths,
so a long hash can carry short streams along. The lowering advances up to
$W$ states per permutation call in the lanes of
\op{vector<$W$\,x\,i64>} values: eight with AVX-512, four with AVX2, two on
baseline x86-64.

\begin{figure}[t]
\begin{lstlisting}[basicstyle=\ttfamily\fontsize{7.6}{9.2}\selectfont]
plan(steps[0..n), W, cost):
  occupancy = []       // active members per step
  for i in members, longest first:
    best = none
    for at in 0 .. len(occupancy):
      if some step t in [at, at+steps[i]) has
         occupancy[t] = W: continue
      c = sum over those t of
          cost(occupancy[t]+1) - cost(occupancy[t])
      if best = none or c < bestcost:
        best, bestcost = at, c
    start[i] = best
    occupancy[best .. best+steps[i]) += 1
\end{lstlisting}
\caption{The step plan of a batch. \op{cost($a$)} is the step cost of a
permutation call wide enough for $a$ states (0 for none); steps past the
end of \op{occupancy} count as empty.}
\label{fig:plan}
\end{figure}

\emph{The plan.} Which members share a call is decided at compile time.
A member is reduced to its number of \emph{steps}, the blocks it absorbs
plus the blocks it squeezes, less one; it occupies a lane in that many
consecutive permutation calls. A call with $a$ active members has the
width $a$ rounded up to a power of two and is priced by the target's
\emph{step cost} for that width. \Cref{fig:plan} gives the algorithm: a
greedy list scheduler that takes the members longest first and starts
each where it adds the least cost. As members finish, calls narrow;
spare lanes are permuted idle. Planning costs $O(n\,T s)$ for $n$
members, $T$ steps in total and at most $s \le 24$ steps per member (the
largest batch has 71 members).

Two tables of step costs exist. The default was measured on the Xeon with
AVX-512 (225, 215, 223 and 310\,ns for one, two, four and eight states)
and is also used for AVX2 and baseline x86-64. For the
Cortex-A76 it is 377, 754 and 1080\,ns: four states take as long as three
single ones, and with those costs the plan no longer carries a state in a
wider call for nothing. As an example, ML-KEM-768 key generation with
AVX-512 performs its 43 permutations in 14 calls: one eight-wide, eight
four-wide and five single, corresponding to 45 lane slots, two of which
are idle.

To give the planner more to work with, key checks and key hashes are
moved into the kernels whose streams they can join, and the signing loop
computes the next attempt's mask streams together with the current
attempt's commitment hash. A batch squeezes a fixed number of blocks for
each sampler: three for an ML-KEM matrix stream, five for an ML-DSA one.

With batching every operation takes \N{less-x86-batch-all}\% less time
with AVX-512, by far the largest single effect. Whether to batch is a
target switch: on the X60 operations built with a batched vector permutation
take 30--50\% longer than with the scalar one, so RVV builds hash one
state at a time. Unrolled, the permutation is about 19\,KB of x86 code
per width, and four widths exceed the first-level instruction cache, an
effect a microbenchmark hides; with the rounds as a loop (1.4\,KB per
width) ML-DSA-44 signing and ML-KEM encapsulation took about 5\% less
time.

\paragraph{Row-wise hashing.} With everything else batched, one long
computation in key generation still runs alone: the hash of the public
key, which needs the complete key. It is 9 of the 43 permutations of
ML-KEM-768 key generation but more than half of its Keccak time once the
others advance several at a call. The remedy uses the algebra: row $i$ of
$t = As + e$ needs only row $i$ of $A$. Members of a \op{sha3.batch} can
be parts of a hash: an \emph{open} member absorbs whole blocks without
padding and yields its state, and a \emph{resumed} member continues from
one. The pass computes the rows one after another and lets the batch that
samples row $i$ carry the next blocks of the key hash, as far as the
bytes of the rows already packed reach.

The rewrite preserves the hash by construction. The message is kept as
pieces in canonical order, and only a contiguous, already computed prefix
is absorbed early; the sponge never holds a partial block, and the padded
final block belongs to a last, resumed member where the original hash
stood. The rewrite adds one dependency: the
streams of row $i$ wait for the rows before it. Which rows carry blocks
is decided from the planned cost of \cref{fig:plan}, first row by row and
then over all subsets of rows (at most 127), and it varies: for
ML-KEM-768 with AVX-512, rows 1 and 2 carry five of the nine blocks; with
the Cortex-A76's costs only row 2 does; ML-KEM-512 never uses the
rewrite. It also applies to the commitment hash of ML-DSA verification.
Key generation takes up to \N{most-x86-rows-keygen}\% less time with
AVX-512 and verification up to \N{most-x86-rows-verify}\%. A hand-written
library can interleave the key hash with sampling too, for each scheme
and width; here it is one rewrite whose decision is recomputed for every
parameter set and cost table.

\paragraph{Resuming a stream.} A matrix stream of ML-KEM leaves its batch
as three blocks, enough for all but one stream in 120. Each stream also
brings the part of its state that is not in its last block, so a stream
that needs a fourth block permutes once more (\op{sha3.resume}) instead
of restarting its sponge from the seed. About 3\% (ML-KEM-512) to
12\% (ML-KEM-1024) of keys have such a stream.

\paragraph{Three-input logic.} AVX-512 computes any three-input Boolean
function in one instruction. The lowering uses it in the $\theta$ step;
a round is then about 90 vector operations against about 150 scalar
ones, and even a single state runs in vector registers.

\paragraph{The permutation as generated assembly.} For one state, LLVM's
output is far from what two of our cores can do. On RV64 the 25 lanes do
not fit in the registers, and LLVM's code executes about 820 spill
instructions per permutation. The pass \pass{pqc-keccak-rv64-asm}
allocates registers with Belady's furthest-next-use
rule~\cite{belady} and orders the instructions with a list scheduler for
the X60's in-order dual-issue pipeline: 336 spills, and about 1780 cycles
per permutation instead of 2550. On AArch64 all lanes fit in registers
and a rotation can be the shifted operand of the instruction that
consumes the lane~\cite{hybridkeccak}; the pass
\pass{pqc-keccak-aarch64-asm} emits 104 instructions a round instead of
LLVM's 146: 377\,ns instead of about 500 on the Cortex-A76, and 753
instead of 1119 on the Cortex-A55. Both passes interpret the instruction sequence they are about
to emit on one fixed input against a reference permutation. Whole
operations take \N{less-riscv-asm-all}\% less time on the X60 and
\N{less-a76-asm-all}\% less on the Cortex-A76.

\paragraph{Four states on AArch64, chosen per core.} LLVM's NEON code for
a four-state batch is slower than four single calls. Following Becker and
Kannwischer~\cite{hybridkeccak}, whose hand-written kernel of this kind
ships in mlkem-native, the compiler emits a kernel that runs two states
in vector registers and, interleaved with them, two on the general
registers. On the Cortex-A76 operations take \N{less-a76-batch-all}\%
less time; on the Cortex-A55 the same kernel costs 20--40\% more. Both
cores sit in the same system-on-chip, so an AArch64 library carries both
sets of kernels, and the runtime takes the four-state set when its
thread is on a core of the Cortex-A76 design.

%% file: sections/evaluation.tex
\section{Evaluation}
\label{sec:evaluation}

We ask three questions. Is code compiled from one description competitive
with hand-written back ends, both as a released library integrates them
(\cref{sec:results}) and as their upstream projects offer them
(\cref{sec:upstream})? Which optimizations account for the result
(\cref{sec:ablation})? And at which level does the advantage arise
(\cref{sec:kernels})?

\subsection{Setup}
\label{sec:setup}

\begin{table*}[t]
\centering
\small
\caption{Platforms and builds. Every library is compiled at \op{-O3}.
``Upstream'' is mlkem-native v1.2.0 and mldsa-native v1.0.0-beta2, the
versions liboqs~0.16.0 bundles, built on their own with all their native
back ends.}
\label{tab:platforms}
\begin{tabular}{@{}L{0.215\textwidth}L{0.17\textwidth}L{0.27\textwidth}L{0.27\textwidth}@{}}
\toprule
Core and system & \sys{} build & liboqs 0.16.0 build & Upstream build \\
\midrule
SpacemiT X60, 1.6\,GHz, RVV~1.0, 256-bit vectors (Banana Pi BPI-F3);
  Linux~6.17, governor \op{performance}
  & \op{--target rvv}; \op{rv64gcv} with Zba, Zbb, Zbc, Zbs
  & C code of both libraries and XKCP's C Keccak (liboqs integrates no
    RISC-V back end); Clang~22.1.8, same extensions
  & RVV arithmetic back end for ML-KEM; ML-DSA and Keccak in C;
    Clang~22.1.8, same extensions \\[2pt]
Cortex-A76 (2.3\,GHz) and Cortex-A55 (1.8\,GHz), no SHA-3 extension
  (RK3588, Orange Pi 5 Plus); Linux~6.1, governor \op{ondemand}
  & \op{--target aarch64}; one library for both cores
  & NEON arithmetic back ends, XKCP's C Keccak; GCC~11.4,
    \op{-march=native}
  & NEON arithmetic; Keccak assembly for one state and, as a scalar/NEON
    hybrid, for four; Clang~22.1.8 \\[2pt]
Xeon Silver 4410Y, AVX-512; Linux~6.8, governor \op{schedutil}, turbo on
  & native; ML-DSA strips of 16
  & run-time dispatch: AVX2 arithmetic back ends, AVX-512VL Keccak;
    Clang~22.1.8, \op{-march=native}
  & AVX2 arithmetic, four-state AVX2 Keccak, one state in C;
    Clang~22.1.8, \op{-mavx2 -mbmi2} \\[2pt]
same Xeon, AVX2
  & \op{x86-64-v3}
  & built for Haswell: AVX2 back ends, XKCP's AVX2 Keccak; GCC~11.4
  & as above \\
\bottomrule
\end{tabular}
\end{table*}

\Cref{tab:platforms} lists the five configurations. \sys{} is at revision
\op{a444275}, built against LLVM/MLIR~22.1.8 (the \op{apt.llvm.org}
packages, LLVM commit \op{e80beda}); Clang from the same release compiles
the generated LLVM IR at \op{-O3}.

\paragraph{What liboqs~0.16.0 runs.} The first baseline is
liboqs~0.16.0~\cite{liboqs016} in a minimal build of the six parameter
sets, without OpenSSL. It takes ML-KEM from mlkem-native v1.2.0 and ML-DSA
from mldsa-native v1.0.0-beta2~\cite{mlkemnative,mldsanative} and links
both to its own SHA-3, a copy of the XKCP~\cite{xkcp}. What it builds
from these differs from what upstream offers. On \emph{x86-64} it uses
the AVX2 arithmetic back ends and XKCP's AVX2 Keccak; a distribution
build on the Xeon dispatches to an AVX-512VL Keccak, so the AVX2 column
compares our \op{x86-64-v3} build with a liboqs built for Haswell. On
\emph{AArch64} it uses the NEON arithmetic back ends but hashes with
XKCP's C code, one state at a time, although upstream ships Keccak
assembly for AArch64, including the four-state hybrid
kernel~\cite{hybridkeccak}. On \emph{RISC-V} it is C only: mlkem-native
has had an RVV back end since v1.1.0, which liboqs~0.16.0 does not
integrate, and mldsa-native v1.0.0-beta2 has none.

\paragraph{Upstream builds.} To compare with every back end that exists
upstream as well, as a second
baseline we build the two libraries at the bundled versions on their own
(single-compilation-unit builds with the arithmetic and FIPS-202 native
back ends, Clang~22.1.8, \op{-O3}) behind a small shim with the entry
points the harness calls; the last column of \cref{tab:platforms} says
what that selects.

\paragraph{Harness.} One program loads the libraries, pins itself to a
core and, for each operation, first checks every library's output on all
inputs against the baseline's, byte for byte. After a warm-up of at least
200\,ms it calibrates the number of repetitions. A \emph{sample} is the
mean wall-clock time of an operation over a corpus of 32 inputs
(generated from fixed seeds; 32-byte messages, empty context), repeated
to fill the sample length; in every round the libraries are sampled one
after another in rotating order. We report medians over the rounds:
\N{samples-avx512} samples of \N{ms-avx512}\,ms on the Xeon,
\N{samples-x60} of \N{ms-x60}\,ms on the X60 and \N{samples-a76} of
\N{ms-a76}\,ms on the RK3588.

\paragraph{Comparable work.} All libraries are called through their
public byte-oriented interfaces. ML-KEM uses derandomized entry points;
for ML-DSA all libraries receive the same 32 random bytes, so they
compute the same keys and signatures with the same number of attempts.
Both sides perform the input checks of FIPS~203 on every call, and
neither runs a pairwise consistency test.

Throughout, \emph{relative time} is $T_{\text{ours}}/T_{\text{baseline}}$
(below~1 is faster), \emph{speedup} is its inverse, ``$p$\% less time''
is a reduction of $T$ and ``$+p$\% in speed'' an increase of $1/T$.

\subsection{Against liboqs 0.16.0}
\label{sec:results}

\begin{table*}[t]
\centering
\small
\caption{Median time per operation of \sys{} in microseconds, and relative
to liboqs~0.16.0 as released on the same machine (rel.\ $=
T_{\text{ours}}/T_{\text{liboqs}}$, lower is faster).}
\label{tab:results}
\input{gen/results}
\end{table*}

\begin{figure}[t]
\centering
\includegraphics[width=\columnwidth]{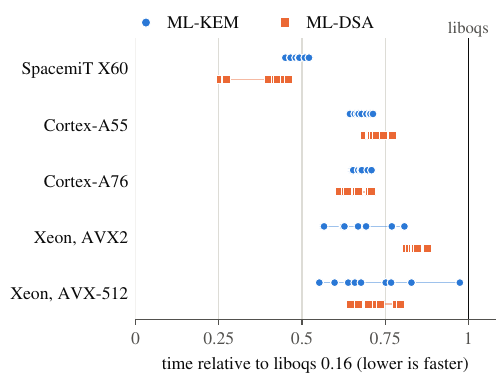}
\caption{Time relative to liboqs~0.16.0 for the nine operations of each
scheme (one mark each) on the five configurations.}
\label{fig:relative}
\end{figure}

\Cref{tab:results} and \cref{fig:relative} give the result. Across the
\N{count-all} benchmark cases, the measured median time of \sys{} is lower
than that of the evaluated liboqs~0.16.0 configuration in every case; in
\N{count-every-round} of them it is lower in every round of the run.

\emph{RISC-V.} On the X60 the generated code takes \N{rel-x60}\x{} the
time of liboqs; ML-DSA signing gains most (\N{rel-x60-sign}\x{}).

\emph{AArch64.} The relative time is \N{rel-a76}\x{} on the Cortex-A76
and \N{rel-a55}\x{} on the Cortex-A55, with one library of ours running
different Keccak kernels on the two cores. Since liboqs hashes in C on
this architecture, much of this margin is Keccak (\cref{sec:upstream}).

\emph{x86-64.} With AVX-512 the relative time is \N{rel-avx512}\x{} and
with AVX2 \N{rel-avx2}\x{}. The margin is widest for ML-KEM decapsulation
(\N{rel-avx512-decaps}\x{} and \N{rel-avx2-decaps}\x{}) and narrowest for
ML-KEM-512 key generation with AVX-512 (\N{rel-worst}\x{}) and for
ML-DSA with AVX2 (\N{rel-avx2-dsa}\x{}).

\subsection{Against the upstream libraries}
\label{sec:upstream}

\begin{table}[t]
\centering
\footnotesize
\setlength{\tabcolsep}{4.5pt}
\caption{Time of \sys{} relative to mlkem-native v1.2.0 and mldsa-native
v1.0.0-beta2 built on their own with all native back ends
(\cref{tab:platforms}). Bold: \sys{} is slower.}
\label{tab:upstream}
\input{gen/upstream}
\end{table}

\Cref{tab:upstream} repeats the comparison against the upstream builds;
\sys{} has the lower median in \N{up-count-faster} of \N{up-count-all}
cases. On the \emph{Cortex-A76}, where upstream's Keccak assembly
includes the hybrid four-state kernel that our compiler also generates,
the relative time is \N{up-a76}\x{};
on the \emph{Cortex-A55} it is \N{up-a55}\x{}. On the \emph{X60}, the RVV
back end brings the relative time for ML-KEM to \N{up-x60-kem}\x{} from
\N{rel-x60-kem}\x{} (enabling only that back end inside liboqs gives
\N{rvvback-x60-kem}\x{}); for ML-DSA upstream is C and the comparison is
unchanged. On the \emph{Xeon}, the upstream builds have no AVX-512 code
(\N{up-avx512}\x{}); against our AVX2 build the
relative time is \N{up-avx2-kem}\x{} for ML-KEM and \N{up-avx2-dsa}\x{}
for ML-DSA.

Taking for each configuration the stronger baseline, the generated code
is ahead by 5--10\% in the geometric mean on the Cortex cores, by about a
quarter for ML-KEM and more than half for ML-DSA on the X60, by 3\%
(ML-DSA) to 18\% (ML-KEM) with AVX2, and by \N{rel-avx512}\x{} with
AVX-512, with \N{up-count-slower} single cases behind
(\cref{tab:upstream}). The generated code is thus competitive with
the evaluated hand-written back ends on all five configurations, and clearly ahead where the
hand-written code lacks a back end or a wide Keccak.

\subsection{What each optimization contributes}
\label{sec:ablation}

\begin{figure*}[t]
\centering
\includegraphics[width=\textwidth]{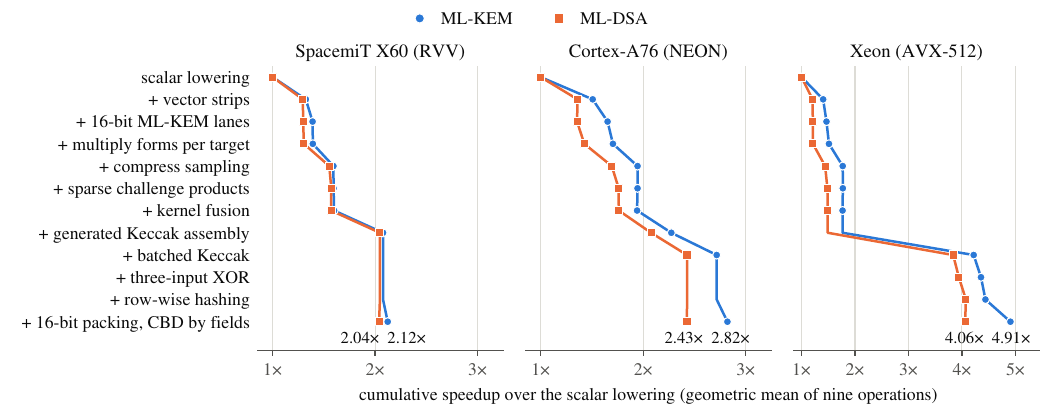}
\caption{Cumulative speedup over the scalar lowering as the optimizations
of \cref{sec:optimizations} are added from top to bottom. A step without a
mark does not apply to that target.}
\label{fig:ablation}
\end{figure*}

\begin{table}[t]
\centering
\footnotesize
\setlength{\tabcolsep}{3pt}
\caption{What each optimization adds to the speed of the build above it,
as an increase of speed in percent (geometric mean of the nine operations of a scheme;
$\cdot$\,: under 0.5\%; blank: not applicable). On the Cortex-A76,
``batched Keccak'' is the four-state kernel and includes row-wise
hashing.}
\label{tab:steps}
\input{gen/steps}
\end{table}

For the ablation we built the library repeatedly, starting from the
\emph{scalar lowering} and adding one optimization at a time in the order
of the pipeline. The scalar lowering emits every ring operation as the
loops of the reference C code, hashes one state at a time with a
permutation compiled by LLVM, samples with branches, and multiplies by the
challenge through the NTT; LLVM's auto-vectorizer is enabled throughout.
It stands
for what LLVM obtains from the same algorithms written as plain loops.
Every intermediate build passes the interoperability checks of
\cref{sec:correctness}. Each build is timed against liboqs in the same
run, and \cref{fig:ablation} and \cref{tab:steps} report geometric means
of the nine operations of a scheme.

\emph{Vector strips} are worth \N{strips-all}\x{} by themselves.
\emph{Hashing} is then the largest factor everywhere, in the form each
target admits: eight states per call on the Xeon
($+$\N{gain-x86-batch-kem}\% and $+$\N{gain-x86-batch-dsa}\% in speed for
the two schemes), generated assembly on the X60
($+$\N{gain-riscv-asm-kem}\%), and generated assembly followed by the
four-state kernel on the Cortex-A76 ($+$\N{gain-a76-asm-kem}\%, then
$+$\N{gain-a76-batch-kem}\%). \emph{Compress sampling} adds
\N{compress-all}\% on every target. The remaining steps are small in the
mean because each concentrates on one kind of operation.

In
total, in the geometric mean over a scheme's nine operations, the
optimizations make the code \N{total-riscv-kem}\x{} and
\N{total-riscv-dsa}\x{} faster than the scalar lowering on the X60
(ML-KEM and ML-DSA), \N{total-a76-kem}\x{} and \N{total-a76-dsa}\x{} on
the Cortex-A76, and \N{total-x86-kem}\x{} and \N{total-x86-dsa}\x{} on the
Xeon.

\subsection{Where the speed comes from}
\label{sec:kernels}

The advantage of \sys{} lies mainly above the arithmetic
kernels. On the Xeon it comes from how many
permutation calls an operation makes, samplers that rarely take the slow
path, and encodings fused into single loops. On the Cortex cores and the
X60 the larger part is Keccak itself (\cref{sec:upstream}).
Decisions about how kernels are combined are within reach of a
hand-written library (mlkem-native samples four matrix entries per
batched Keccak call), but there each is written and maintained per
operation; the compiler derives them from the description.

The x86-64 library with AVX-512 is 1.09\,MB for all six parameter sets
(minimal liboqs: 1.08\,MB), and the \sys{} passes take 3 to 25\,s per
parameter set on the Xeon.

%% file: gen/results.tex
% Written by scripts/gen.py from data/head; do not edit.
\begin{tabular}{@{}ll>{\raggedleft\arraybackslash}p{2.6em}>{\raggedleft\arraybackslash}p{2.1em}@{\hspace{1.6em}}>{\raggedleft\arraybackslash}p{2.6em}>{\raggedleft\arraybackslash}p{2.1em}@{\hspace{1.6em}}>{\raggedleft\arraybackslash}p{2.6em}>{\raggedleft\arraybackslash}p{2.1em}@{\hspace{1.6em}}>{\raggedleft\arraybackslash}p{2.6em}>{\raggedleft\arraybackslash}p{2.1em}@{\hspace{1.6em}}>{\raggedleft\arraybackslash}p{2.6em}>{\raggedleft\arraybackslash}p{2.1em}@{}}
\toprule
 & & \multicolumn{2}{c}{SpacemiT X60} & \multicolumn{2}{c}{Cortex-A55} & \multicolumn{2}{c}{Cortex-A76} & \multicolumn{2}{c}{Xeon, AVX2} & \multicolumn{2}{c}{Xeon, AVX-512} \\
\cmidrule(lr){3-4}\cmidrule(lr){5-6}\cmidrule(lr){7-8}\cmidrule(lr){9-10}\cmidrule(lr){11-12}
 & & \textmu s & rel. & \textmu s & rel. & \textmu s & rel. & \textmu s & rel. & \textmu s & rel. \\
\midrule
ML-KEM-512 & KeyGen & 44.2 & 0.49 & 32.7 & 0.71 & 13.3 & 0.71 & 4.86 & 0.77 & 3.47 & 0.97 \\
 & Encaps & 47.1 & 0.45 & 35.5 & 0.64 & 15.1 & 0.70 & 4.89 & 0.69 & 3.29 & 0.75 \\
 & Decaps & 60.2 & 0.49 & 45.8 & 0.66 & 18.3 & 0.68 & 5.38 & 0.56 & 3.75 & 0.64 \\
ML-KEM-768 & KeyGen & 70.4 & 0.47 & 52.2 & 0.67 & 20.5 & 0.65 & 7.08 & 0.67 & 4.72 & 0.77 \\
 & Encaps & 76.9 & 0.47 & 57.6 & 0.67 & 22.2 & 0.65 & 6.96 & 0.62 & 4.53 & 0.66 \\
 & Decaps & 95.0 & 0.51 & 72.0 & 0.68 & 28.3 & 0.68 & 8.39 & 0.57 & 4.99 & 0.55 \\
ML-KEM-1024 & KeyGen & 110 & 0.49 & 81.7 & 0.71 & 31.9 & 0.68 & 11.6 & 0.81 & 6.90 & 0.83 \\
 & Encaps & 118 & 0.48 & 88.9 & 0.69 & 33.5 & 0.65 & 10.7 & 0.69 & 6.39 & 0.68 \\
 & Decaps & 142 & 0.52 & 108 & 0.70 & 41.0 & 0.67 & 12.6 & 0.63 & 7.33 & 0.60 \\
\midrule
ML-DSA-44 & KeyGen & 165 & 0.43 & 132 & 0.71 & 49.9 & 0.67 & 18.4 & 0.87 & 10.2 & 0.80 \\
 & Sign & 510 & 0.25 & 427 & 0.74 & 157 & 0.71 & 55.7 & 0.82 & 33.8 & 0.70 \\
 & Verify & 163 & 0.40 & 136 & 0.72 & 52.2 & 0.71 & 19.5 & 0.88 & 11.3 & 0.78 \\
ML-DSA-65 & KeyGen & 287 & 0.45 & 226 & 0.70 & 82.0 & 0.64 & 30.3 & 0.83 & 15.3 & 0.70 \\
 & Sign & 640 & 0.27 & 542 & 0.77 & 193 & 0.70 & 66.7 & 0.81 & 38.6 & 0.65 \\
 & Verify & 271 & 0.42 & 222 & 0.72 & 81.9 & 0.66 & 30.3 & 0.81 & 16.2 & 0.70 \\
ML-DSA-87 & KeyGen & 476 & 0.46 & 374 & 0.69 & 134 & 0.61 & 48.5 & 0.84 & 24.0 & 0.72 \\
 & Sign & 1032 & 0.27 & 916 & 0.77 & 305 & 0.66 & 106 & 0.84 & 59.1 & 0.67 \\
 & Verify & 464 & 0.45 & 373 & 0.71 & 134 & 0.63 & 48.7 & 0.85 & 25.2 & 0.74 \\
\midrule
\multicolumn{2}{@{}l}{ML-KEM, geometric mean} &  & 0.48 &  & 0.68 &  & 0.67 &  & 0.66 &  & 0.71 \\
\multicolumn{2}{@{}l}{ML-DSA, geometric mean} &  & 0.37 &  & 0.72 &  & 0.66 &  & 0.84 &  & 0.72 \\
\bottomrule
\end{tabular}

%% file: gen/upstream.tex
% Written by scripts/gen.py from data/upstream; do not edit.
\begin{tabular}{@{}llrrrrr@{}}
\toprule
 & & X60 & A55 & A76 & AVX2 & AVX-512 \\
\midrule
ML-KEM-512 & KeyGen & 0.76 & 0.96 & \textbf{1.04} & 0.98 & 0.71 \\
 & Encaps & 0.74 & 0.86 & 0.98 & 0.85 & 0.55 \\
 & Decaps & 0.75 & 0.88 & 0.91 & 0.69 & 0.47 \\
ML-KEM-768 & KeyGen & 0.73 & 0.90 & 0.95 & 0.85 & 0.56 \\
 & Encaps & 0.73 & 0.88 & 0.91 & 0.76 & 0.47 \\
 & Decaps & 0.73 & 0.89 & 0.91 & 0.72 & 0.42 \\
ML-KEM-1024 & KeyGen & 0.73 & 0.92 & \textbf{1.01} & 0.98 & 0.58 \\
 & Encaps & 0.72 & 0.89 & 0.94 & 0.81 & 0.49 \\
 & Decaps & 0.72 & 0.90 & 0.92 & 0.76 & 0.46 \\
\midrule
ML-DSA-44 & KeyGen & 0.45 & 0.89 & 0.99 & \textbf{1.06} & 0.58 \\
 & Sign & 0.25 & 0.89 & 0.91 & 0.95 & 0.59 \\
 & Verify & 0.41 & 0.92 & 0.99 & \textbf{1.04} & 0.60 \\
ML-DSA-65 & KeyGen & 0.47 & 0.88 & 0.94 & 0.96 & 0.43 \\
 & Sign & 0.27 & 0.92 & 0.91 & 0.91 & 0.53 \\
 & Verify & 0.43 & 0.89 & 0.94 & 0.95 & 0.51 \\
ML-DSA-87 & KeyGen & 0.48 & 0.86 & 0.94 & 0.97 & 0.48 \\
 & Sign & 0.27 & 0.92 & 0.89 & 0.94 & 0.51 \\
 & Verify & 0.46 & 0.87 & 0.93 & 0.96 & 0.50 \\
\midrule
\multicolumn{2}{@{}l}{ML-KEM, geom.\ mean} & 0.73 & 0.90 & 0.95 & 0.82 & 0.52 \\
\multicolumn{2}{@{}l}{ML-DSA, geom.\ mean} & 0.38 & 0.89 & 0.94 & 0.97 & 0.52 \\
\bottomrule
\end{tabular}

%% file: gen/steps.tex
% Written by scripts/gen.py from data/chain and data/head; do not edit.
\begin{tabular}{@{}l@{\hspace{0.6em}}rrrrrr@{}}
\toprule
 & \multicolumn{2}{c}{X60} & \multicolumn{2}{c}{A76} & \multicolumn{2}{c}{AVX-512} \\
\cmidrule(lr){2-3}\cmidrule(lr){4-5}\cmidrule(l){6-7}
Optimization & KEM & DSA & KEM & DSA & KEM & DSA \\
\midrule
Vector strips & $+32$ & $+30$ & $+51$ & $+36$ & $+40$ & $+21$ \\
16-bit ML-KEM lanes & $+5$ & $\cdot$ & $+10$ & $\cdot$ & $+4$ & $\cdot$ \\
Multiply forms & $\cdot$ & $+1$ & $+3$ & $+5$ & $+3$ & $\cdot$ \\
Compress sampling & $+14$ & $+19$ & $+14$ & $+19$ & $+17$ & $+19$ \\
Sparse challenge & $\cdot$ & $+1$ & $\cdot$ & $+4$ & $\cdot$ & $+3$ \\
Kernel fusion & $\cdot$ & $\cdot$ & $\cdot$ & $\cdot$ & $\cdot$ & $\cdot$ \\
Keccak as assembly & $+30$ & $+30$ & $+17$ & $+18$ &  &  \\
Batched Keccak &  &  & $+19$ & $+17$ & $+139$ & $+158$ \\
Three-input XOR &  &  &  &  & $+3$ & $+3$ \\
Row-wise hashing &  &  &  &  & $+2$ & $+3$ \\
16-bit packing, CBD & $+2$ & $\cdot$ & $+4$ & $\cdot$ & $+11$ & $\cdot$ \\
\midrule
All (speedup, \x) & 2.12 & 2.04 & 2.82 & 2.43 & 4.91 & 4.06 \\
\bottomrule
\end{tabular}

%% file: sections/correctness.tex
\section{Validation}
\label{sec:correctness}

Each layer has its own oracle, and the whole is compared with
independent implementations.

\emph{Per dialect.} The lowered hash arithmetic is straight-line, so a
\op{sha3} operation on a constant folds to its digest at compile time;
known-answer tests are then checks of the folded IR, and a second set
runs the same hashes through the JIT. Samplers and ring operations are
run against Python models transcribed from the algorithms of FIPS~203 and
FIPS~204 (for ML-KEM-768 and ML-DSA-65). The ML-KEM model's encapsulation
key for one seed equals the one OpenSSL~3.5.5~\cite{openssl} derives, which pins the
conventions the lower layers rely on to an outside implementation. These
tests exercise the reference lowering; the strip lowering is tied to it
by differential tests on pseudo-random inputs and by the suite below.

\emph{Whole library.} An interoperability suite drives the C API against
liboqs~0.16.0 with 338 checks over the six parameter sets, 228 of valid
and 110 of invalid use: keys, ciphertexts, shared secrets and signatures
equal liboqs's byte for byte; signatures verify in both directions for
message lengths from 0 to 64\,KiB, contexts of 0, 1 and 255 bytes and
both randomizer modes; implicit rejection gives liboqs's result; an
encapsulation key with a coefficient not below $q$, a decapsulation key
with a wrong hash, tampered signatures, wrong lengths and a failing
random number generator are handled as liboqs handles them. The suite
passed for the final build on every platform and for all builds of the
ablation, and digests of all outputs on fixed seeds were equal on the
five configurations. A further program calls the API with every
caller-visible buffer placed directly before, and then after, an
inaccessible page (1032 calls, no fault). The Keccak assembly passes
interpret the instructions they emit on one input against a reference
permutation.

Our validation focuses on functional correctness and interoperability.
Side-channel resistance, constant-time guarantees, and formal
verification of the generated implementations are outside the scope of
this work.

%% file: sections/related.tex
\section{Related Work}
\label{sec:related}

\paragraph{Hand-optimized implementations.} The techniques \sys{}
automates were developed by hand. Vectorized NTTs with Montgomery
reductions go back to Seiler's AVX2 transform~\cite{seiler} and the AVX2
code of Kyber and Dilithium~\cite{kyber,dilithium}; Becker et al.\ give NEON
transforms with the doubling-multiply form of the Montgomery
step~\cite{neonntt}; Zhang et al.\ implement Keccak, Kyber and Dilithium
for RISC-V with and without the vector extension~\cite{zhangrv}, and
mlkem-native has carried an RVV back end since version 1.1.0.
Gueron and Schlieker vectorized rejection sampling for an earlier
lattice scheme~\cite{gueron}, Zheng et al.\ multiply by the sparse
challenge with shifted additions~\cite{pspm}, and Becker and Kannwischer
introduced the hybrid scalar/vector Keccak for
AArch64~\cite{hybridkeccak}. Batched Keccak
permutations are standard in the XKCP~\cite{xkcp}. mlkem-native and
mldsa-native~\cite{mlkemnative,mldsanative}, which liboqs~\cite{oqs}
ships, and pqm4~\cite{pqm4} for microcontrollers collect such back ends. Our contribution is a single source for all of them,
from which the optimizations above the kernel level are derived rather
than written per operation and target.

\paragraph{Optimizing assembly.} SLOTHY~\cite{slothy} searches for a
better instruction order and register assignment for hand-written
assembly on a given core; CryptOpt~\cite{cryptopt} searches randomly over
x86-64 code for straight-line field arithmetic and verifies the result.
Both work below the level of our optimizations and are complementary.

\paragraph{Languages and compilers for cryptography.}
Jasmin~\cite{jasmin} is a language close to assembly with a verified
compiler, in which Kyber and then ML-KEM have been implemented and proven
correct~\cite{kyberjasmin,kyberjasmin5}; the programmer still writes each
architecture's code. HACL*~\cite{haclstar} and
Fiat-Crypto~\cite{fiatcrypto} produce verified C for symmetric and
elliptic-curve primitives, Usuba~\cite{usuba} compiles bitsliced ciphers
to vector code, and FaCT~\cite{fact} is a language with a type system for
constant-time code. Closest to our arithmetic layer is work on generated
and verified transforms: Hwang et al.\ verify the NTT multiplications of
Kyber, Saber and NTRU, including their range
properties~\cite{verifiedntt}; the NTTs of OpenSSLNTRU come from a
generator that tracks the ranges of intermediate
values~\cite{opensslntru}; Xu et al.\ generate NTTs for ML-KEM, ML-DSA
and FN-DSA from the ring's parameters, with a machine-checked proof for
ML-KEM's and reductions placed by a static bound
analysis~\cite{xu2026ntt}; and Zhang and Franchetti generate GPU code
for cryptographic kernels within SPIRAL~\cite{zhangfranchetti}. While several
of these systems emphasize implementation assurance or the generation of
individual arithmetic kernels, \sys{} focuses on performance portability
across complete cryptographic schemes.

\paragraph{MLIR in cryptography.} HEIR~\cite{heir} is an MLIR-based
compiler for homomorphic encryption with dialects for polynomial rings and
modular arithmetic; a polynomial dialect originating there was
part of upstream MLIR until 2025~\cite{polydialect}. Homomorphic schemes
use the same ring family at much larger degrees and moduli, and HEIR's
effort goes into scheme-level program transformation (parameter
selection, noise management, backends for libraries and hardware). Our
\op{polymod} dialect is narrower and lower: it fixes the two rings'
conventions as the standards do, delays reductions on 16- and 32-bit
lanes, and exists to be lowered to vector code for the complete schemes,
including their hashing and sampling.

\paragraph{Domain-specific code generation.} That a domain-specific
representation can beat a general compiler on portable performance is
established for signal processing by SPIRAL~\cite{spiral} and
FFTW~\cite{fftw} and for image pipelines by Halide~\cite{halide}. Our
passes play the role of a fixed schedule chosen per target; the batch
planner is the one place where a schedule is computed from a cost model.

%% file: sections/conclusion.tex
\section{Conclusion}
\label{sec:conclusion}

Post-quantum cryptography does not have to be written once per instruction
set to be fast. Described in four MLIR dialects at the levels of their
standards, ML-KEM and ML-DSA compile to vector code for RISC-V, x86-64 and
AArch64 whose median time is below that of liboqs~0.16.0 in all
\N{count-all} cases we measured, and below that of the upstream
hand-written libraries with every back end enabled in
\N{up-count-faster} of \N{up-count-all}, by margins from a few percent
on the Cortex cores to a factor of two where the hand-written code has no
back end or no wide Keccak. The generated code is competitive with the
evaluated hand-optimized implementations across all five platform
configurations. Its speed comes from
optimizations that use the structure of the schemes (which hashes are
independent, which rows are complete, which coefficients are bounded),
and that structure is what the dialects keep explicit.

As future work we see two directions: side-channel hardening of the
generated code (a secrecy analysis at the dialect level, constant-time
testing, zeroization) together with conformance testing against the ACVP
vectors; and breadth, in targets (scalable
vectors, Keccak extensions) and in schemes built from the same layers.